\documentclass[twocolumn,apj,numberedappendix,appendixfloats,twocolappendix]{openjournal}

\usepackage[utf8]{inputenc}
\usepackage{graphicx}
\usepackage{xcolor}
\usepackage{amsmath}
\usepackage{txfonts}
\usepackage{url}
\usepackage{hyperref}
\definecolor{linkcolor}{rgb}{0.0,0.3,0.5}
\hypersetup{unicode, colorlinks=true, linkcolor=linkcolor, citecolor=linkcolor,
  filecolor=linkcolor, urlcolor=linkcolor}
\providecommand{\tablefoot}[1]{\par\vspace{3pt}{\footnotesize #1\par}}

\newcommand{\orcidauthor}[3]{\def\orcidtmp{#1}\ifx\orcidtmp\empty\author{#2$^{#3}$}\else\author{\href{https://orcid.org/#1}{#2$^{#3}$}}\fi}

\shorttitle{AGN emission lines in CIGALE-spec}
\shortauthors{Merlin et al.}

\journalinfo{Version \today}\submitted{}
\begin{document}

\title{AGN broad and narrow emission lines in spectro-photometric CIGALE software\vspace{-1.5cm}}

%% TODO: ORCID iDs of the co-authors (empty = no link)
\orcidauthor{0000-0001-6870-8900}{Emiliano Merlin}{1}
\orcidauthor{0000-0002-0939-9156}{Borja P\'erez-D\'iaz}{2}
\orcidauthor{0000-0003-4032-0853}{Amelia Vietri}{1,3}
\orcidauthor{0000-0002-8951-4408}{Lorenzo Napolitano}{2}
\orcidauthor{0000-0002-5688-0663}{Andrea Grazian}{1}
\orcidauthor{0009-0003-7910-0265}{Hao Zhang}{4}
\orcidauthor{0000-0003-0946-6176}{M\'ed\'eric Boquien}{5}
\orcidauthor{0000-0003-3441-903X}{V\'eronique Buat}{4}
\orcidauthor{0000-0002-4193-2539}{Denis Burgarella}{4}
\orcidauthor{0000-0002-0819-241X}{Patrice Theul\'e}{4}
\orcidauthor{0000-0001-6793-2572}{Flaminia Fortuni}{2}

\affiliation{$^1$INAF -- Osservatorio Astronomico di Padova, Vicolo dell'Osservatorio 5, 35122 Padova, Italy}
\affiliation{$^2$INAF -- Osservatorio Astronomico di Roma, Via Frascati 33, 00078 Monte Porzio Catone (Rome), Italy}
\affiliation{$^3$Dipartimento di Fisica e Astronomia ``G. Galilei'', Universit\`a di Padova, Vicolo dell'Osservatorio 3, 35122 Padova, Italy}
\affiliation{$^4$Laboratoire d'Astrophysique de Marseille, Aix-Marseille Universit\'e, CNRS, Technop\^ole de Ch\^ateau-Gombert, 38 rue Fr\'ed\'eric Joliot-Curie, 13013 Marseille, France}
\affiliation{$^5$Universit\'e C\^ote d'Azur, Observatoire de la C\^ote d'Azur, CNRS, Laboratoire Lagrange, 06000 Nice, France}

\thanks{Corresponding author: \href{mailto:emiliano.merlin@inaf.it}{emiliano.merlin@inaf.it}}

\begin{abstract}
Active galactic nuclei, now observed at high redshift with JWST, are key drivers of galaxy evolution. However, characterising their properties is challenging, as broad and narrow emission lines carry a substantial fraction of their rest-frame UV and optical flux. Widely used SED-modelling codes like CIGALE only model the AGN continuum, forcing emission lines to be neglected or spuriously attributed to star formation. Here we present an extension of the Skirtor AGN module of CIGALE-spec, the spectro-photometric version of the code, including broad and narrow emission lines with minimal additions to the parameter space. Eighteen broad and 111 narrow lines are integrated into \texttt{skirtor2016}, taking broad-line ratios from a photoionisation model and narrow-line ratios from a photoionisation grid, with normalisations tied to the disk Ly$\alpha$ continuum. Broad lines are weighted by viewing angle and attenuated by polar dust; narrow lines undergo host and polar extinction. Instrument resolution is taken into account efficiently via LSF-broadened pseudo-filters. An iterative post-fit routine rescales broad Balmer amplitude and width, and selects the narrow-line $(\log U, Z)$ grid point to convergence. We validate the model on 16 targets at $z=3.2\!-\!7.3$ (ten broad-line AGNs and six quiescent controls) with NIRSpec prism spectra and HST and NIRCam photometry. Attributing Balmer and [O\,\textsc{iii}] emission to the AGN lowers $\chi^2$ by a median $\Delta\chi^2=-77$ ($\Delta\mathrm{BIC}=-71$, 12\%) for the AGNs, and suppresses spurious featureless AGN continua in the quiescents. Accounting for instrumental broadening lowers $\chi^2$ by a median $\Delta\chi^2=\Delta\mathrm{BIC}=-60$ (9.4\%) for AGNs and $-5.8$ (2.7\%) for controls. With the standard line ratios, the broad Balmer lines initially show a flux deficit by factors of $1.3\!-\!3.0$ ($3.0\!-\!8.8\sigma$). Iterating the broad amplitude and width and the narrow-line $(\log U, Z)$ grid point yields a further median $\Delta\chi^2=-101$ ($\Delta\mathrm{BIC}=-77$; overall $\Delta\mathrm{BIC}=-157$ and $26\%$ lower $\chi^2$ relative to AGN-line-free fits), recovering broad FWHMs matching G395M grating spectra in three of five targets. This extension enables robust modelling of AGNs (validated here on prism spectra), adding only line widths and narrow-line polar extinction to the parameter space. The code is publicly available.
\end{abstract}


\maketitle

%-------------------------------------------------------------------
\section{Introduction}
\label{sec:intro}

Since the advent of JWST, NIRSpec has provided spectra for a large number of AGNs at $z>4$ \citep[e.g.][]{Kocevski2023,Matthee2024,Napolitano2025}, a population whose classification primarily rests on broad Balmer lines \citep[e.g.][]{Harikane2023,Maiolino2024,Greene2024}.

CIGALE \citep{Boquien2019} is a popular SED-modelling software which models a galaxy SED as the sum of a composite stellar population, its nebular emission, the dust that reprocesses the absorbed light and, optionally, an AGN. The latter can be described by the \textsc{Skirtor} library of two-phase clumpy tori \citep{Stalevski2012,Stalevski2016} as implemented by \citet{Yang2020}, building on the clumpy torus paradigm \citep[e.g.][]{Elitzur2006,Nenkova2008}. The standard public \texttt{skirtor2016} module provides the accretion-disk continuum, the torus emission and a polar dust screen, without emission lines\footnote{The AGN models of \citet{Fritz2006} and \citet{Dale2014}, also available in CIGALE, do not include emission lines either; a separate \textsc{Cloudy}-based AGN line module by \citet{Zhang2026} is discussed below.}: AGN lines are thus either left unfitted, or wrongly fitted with the \texttt{nebular} module, which models H\,\textsc{ii} regions and therefore forces a young burst with completely different ionising conditions in order to reproduce the observed set of emission lines, which are instead powered by the harder ionising radiation irradiating the gas surrounding the AGN. Either way, the stellar and AGN parameters can be biased, % (Sect.~\ref{sec:lines_off}), 
and the line luminosities cannot be trusted for star formation rates, black hole masses or any diagnostic ratios. 

To cope with this, we present an extension of CIGALE-spec \citep[the spectro-photometric version of the software][]{Burgarella2025}, which adds AGN broad and narrow emission lines to the \texttt{skirtor2016} module. The broad-line ratios come from a single photoionisation calculation, the narrow-line ratios from a grid in $\log U$ and metallicity, and the normalisation from the Ly$\alpha$ continuum of the disk (which indirectly traces the ionising photon rate $Q(\mathrm{H})$ via the photoionisation grid; Sect.~\ref{sec:norm}). As a result, including AGN lines adds at most three parameters to the main CIGALE grid (broad-line width, narrow-line width, and the fraction of polar-dust extinction acting on the narrow lines; Sect.~\ref{sec:model}), while the broad Balmer amplitude, broad-line width, and narrow-line $(\log U, Z)$ grid point are determined iteratively after the fit (Sect.~\ref{sec:balmer_scale}). \citet{Zhang2026} recently presented a different CIGALE additional module, that computes AGN lines from a grid of \textsc{Cloudy} \citep{Ferland2017} models normalised to the ionising photon rate of the disk, with ionisation parameter, density, metallicity, X-ray slope and covering factors as free parameters; our implementation aims at keeping the number of new parameters to a minimum, to avoid both a dramatic increase of computational load and unavoidable degeneracies between the parameters that are not available due to the lack of coverage of mid-IR emission lines at high redshift \citep[e.g.][]{PerezDiaz2025,PerezMontero2025}. Our primary goal is to provide a physically consistent treatment of AGN emission in panchromatic galaxy SED modelling, especially where an unmodelled moderate AGN can bias host stellar masses or star-formation rates. We do not aim at a specialised physical model for extreme quasar or Little Red Dot sub-populations; however, we use them here as a stringent stress test in the demanding NIRSpec prism regime.

The paper is structured as follows. Section~\ref{sec:model} describes the line model and the inclusion of the instrumental line-spread function. Section~\ref{sec:valid} applies the model to a sample of JWST targets, Sect.~\ref{sec:cost} analyses the computational efficiency and scaling, Sect.~\ref{sec:open} discusses the open points, and Sect.~\ref{sec:summary} summarises the work. The appendices show fitted test spectra, narrow-line diagnostic diagrams, and the technical reference to work with the new implementation. We use AB magnitudes \citep{Oke1983} and adopt the default CIGALE flat $\Lambda$CDM cosmology with $H_0 = 70.4\,\mathrm{km\,s^{-1}\,Mpc^{-1}}$, $\Omega_{\rm m} = 0.272$, and $\Omega_\Lambda = 0.728$ \citep[7-year WMAP;][]{Komatsu2011}.

%-------------------------------------------------------------------
\section{Description of the model}
\label{sec:model}

The emission lines are added to the \texttt{skirtor2016} module on the same SED data object as the torus, the disk and the polar dust, so that they follow the AGN parameters already explored by the fit: their luminosity is set by the ionising continuum of the disk, and their visibility and reddening by the orientation and the polar dust. Besides the switch that turns them on and the discrete choices of normalisation and extinction, the grid parameters they introduce are the two line widths and the narrow-line polar-dust fraction.

\subsection{Line lists and relative strengths}
\label{sec:lists}

The model carries one list for the broad-line region (BLR) and one for the narrow-line region (NLR), each with rest-frame wavelengths and strengths relative to H$\beta$ (no AGN nebular continuum is included). Following the standard astronomical wavelength convention used in CIGALE, rest-frame line wavelengths below $200\,\mathrm{nm}$ are in vacuum and those above $200\,\mathrm{nm}$ are in air ($\sim 0.18\,\mathrm{nm}\simeq 80\,{\rm km\,s^{-1}}$ at H$\alpha$, negligible at NIRSpec prism resolution $R\sim 30\!-\!300$ though relevant when fitting higher-resolution gratings). The strengths of the broad permitted lines are set mainly by the density and column density of the gas and, at prism resolution, are constrained only through the Balmer series (whose amplitude is fitted separately, see Sect.~\ref{sec:balmer_scale}); therefore, we computed a single list with \textsc{Cloudy} \citep[version 23;][]{Chatzikos2023} for the ionising continuum of the ``mid'' model of \citet{Jin2012b,Jin2012c,Jin2012a}, an average sub-Eddington accretion rate \citep[representative of the bulk of the local and moderate-luminosity AGN population; e.g.][]{Ho2008,Ananna2022}, at $\log U=-2.5$, a low ionisation parameter, as found for the low-ionisation broad-line gas of typical quasars \citep[$\log U<-2$;][]{Negrete2012}.
The list includes 18 permitted and intercombination (O\,\textsc{iv}]) lines spanning rest-frame wavelengths from Ly$\alpha$ ($1216\,\text{\AA}$) to H$\alpha$ ($6563\,\text{\AA}$; forbidden lines are collisionally suppressed at $n_{\rm e}\gtrsim10^9\,{\rm cm^{-3}}$, see e.g. \citealt{Davidson1979,Peterson1997,Osterbrock2006}). Longer-wavelength broad transitions such as He\,\textsc{i}\,$\lambda10830$ and the Paschen series, useful for lower-redshift sources, are not currently included in the BLR list (Sect.~\ref{sec:open}).

Conversely, the strengths of the narrow forbidden lines depend strongly on $\log U$ and metallicity. To cope with this, we computed a grid of \textsc{Cloudy} models: a power-law ionising continuum with fixed $\alpha_{\rm ox}=1.4$, fixed density $n_{\rm e}=500\,{\rm cm^{-3}}$\footnote{These are representative conditions that better reproduce the AGN population at low-$z$ \citep[e.g.][]{PerezDiaz2025, PerezMontero2025}, although we stress that each AGN might show different behaviours as the ionising and physical properties of the gas in the NLR will depend on the actual physics that govern the efficiency of accretion and other intrinsic disparities in the components of the AGN \citep[e.g.][]{Netzer_2015, Zhao_2021}.}, $\log U$ from $-4$ to $-0.5$ in steps of 0.25, and 23 metallicities uniformly spaced by $0.1$\,dex in $\log Z$ from $0.016$ to $2.6\,Z_\odot$ ($Z$ from the oxygen abundance, $12+\log({\rm O/H})=6.9$ to $9.1$ relative to solar $8.69$), with solar S/O and N/O. Fixing $n_{\rm e}=500\,{\rm cm^{-3}}$ (well below the critical density of primary optical lines such as [O\,\textsc{iii}]\,$\lambda5007$) and $\alpha_{\rm ox}=1.4$ keeps the narrow-line grid two-dimensional: density-sensitive doublets are unresolved at prism resolution, while moderate variations in $\alpha_{\rm ox}$ primarily alter high-ionisation UV/mid-IR lines and are largely degenerate with $\log U$ in low-resolution spectra. The table holds 108 lines from Ly$\alpha$ to the mid-infrared fine-structure transitions, including the Paschen and Brackett series, He\,\textsc{i} and [Fe\,\textsc{ii}]; the ratios are interpolated linearly in $\log U$ and $\log Z$. H$\beta$ sets the unity reference ($w_{{\rm H}\beta}\equiv 1$), while two transitions absent from the external table (Pa10 and [C\,\textsc{ii}]\,158\,$\mu$m) retain fixed fallback ratios from a built-in single-model narrow-line list. %, which remains available. 
Rather than sampling $(\log U, Z)$ directly inside the main CIGALE grid, which would multiply the total model count by up to $345$ (Sect.~\ref{sec:cost}), we treat the $(\log U, Z)$ grid point as a configuration parameter fixed at $\log U=-2.5$ and $Z=Z_\odot$ (Table~\ref{tab:lines}) during the initial fit and selected iteratively post-fit (Sect.~\ref{sec:balmer_scale}).

\begin{table*}
\caption{AGN line lists: rest-frame wavelength and strength relative to H$\beta$ in the broad (BLR) list and in the narrow (NLR) list at the starting $(\log U, Z)$ grid point of the narrow-line table ($\log U=-2.5$, $Z=Z_\odot$; Sect.~\ref{sec:lists}). The broad H$\alpha$/H$\beta$ is 3.88, the narrow one 2.85. Pa10 and [C\,\textsc{ii}]\,158\,$\mu$m are absent from the external table and retain fallback ratios from the built-in narrow-line list. Wavelengths as tabulated in the code: in vacuum below $200\,\mathrm{nm}$ and in air above $200\,\mathrm{nm}$.}
\label{tab:lines}
\centering\small
\begin{tabular}{lrrr@{\hspace{1em}}|@{\hspace{1em}}lrrr}
\hline\hline
line & $\lambda$ & BLR & NLR & line & $\lambda$ & BLR & NLR \\ \hline
Ly$\alpha$ & 1216\,\AA & 28.3 & 0.33 & {[O\,\textsc{ii}]} & 7329\,\AA & -- & 0.0281 \\
N\,\textsc{v} & 1239\,\AA & 0.009 & 0.0202 & {[O\,\textsc{ii}]} & 7330\,\AA & -- & 0.0272 \\
N\,\textsc{v} & 1243\,\AA & 0.006 & 0.0111 & {[Ar\,\textsc{iii}]} & 7751\,\AA & -- & 0.057 \\
Si\,\textsc{iv} & 1394\,\AA & 0.32 & 0.106 & Pa10 & 9015\,\AA & -- & 0.0182 \\
O\,\textsc{iv}] & 1397\,\AA & 0.03 & 0.009 & {[S\,\textsc{iii}]} & 9069\,\AA & -- & 0.83 \\
O\,\textsc{iv}] & 1400\,\AA & 0.07 & 0.0251 & Pa9 & 9229\,\AA & -- & 0.0234 \\
O\,\textsc{iv}] & 1401\,\AA & 0.39 & 0.071 & {[S\,\textsc{iii}]} & 9530\,\AA & -- & 2.08 \\
Si\,\textsc{iv} & 1403\,\AA & 0.22 & 0.0706 & Pa$\epsilon$ & 9546\,\AA & -- & 0.0334 \\
O\,\textsc{iv}] & 1405\,\AA & 0.22 & 0.0671 & Pa$\delta$ & 1.00\,$\mu$m & -- & 0.0504 \\
O\,\textsc{iv}] & 1407\,\AA & 0.07 & 0.0247 & He\,\textsc{i} & 1.08\,$\mu$m & -- & 0.176 \\
{[N\,\textsc{iv}]} & 1483\,\AA & -- & 0.0834 & Pa$\gamma$ & 1.09\,$\mu$m & -- & 0.0812 \\
N\,\textsc{iv}] & 1486\,\AA & -- & 0.0563 & {[Fe\,\textsc{ii}]} & 1.26\,$\mu$m & -- & 3.94 \\
C\,\textsc{iv} & 1548\,\AA & 2.59 & 0.739 & Pa$\beta$ & 1.28\,$\mu$m & -- & 0.146 \\
C\,\textsc{iv} & 1551\,\AA & 1.44 & 0.414 & {[Fe\,\textsc{ii}]} & 1.29\,$\mu$m & -- & 0.0982 \\
He\,\textsc{ii} & 1640\,\AA & 2.37 & 2.24 & {[Fe\,\textsc{ii}]} & 1.32\,$\mu$m & -- & 1.04 \\
O\,\textsc{iii}] & 1661\,\AA & -- & 0.128 & {[Fe\,\textsc{ii}]} & 1.37\,$\mu$m & -- & 0.622 \\
O\,\textsc{iii}] & 1666\,\AA & -- & 0.376 & {[Fe\,\textsc{ii}]} & 1.64\,$\mu$m & -- & 3.33 \\
N\,\textsc{iii}] & 1747\,\AA & -- & 0.01 & Br10 & 1.74\,$\mu$m & -- & 0.008 \\
N\,\textsc{iii}] & 1748\,\AA & -- & 0.0233 & {[Fe\,\textsc{ii}]} & 1.81\,$\mu$m & -- & 0.66 \\
N\,\textsc{iii}] & 1749\,\AA & -- & 0.1 & Br$\epsilon$ & 1.82\,$\mu$m & -- & 0.011 \\
N\,\textsc{iii}] & 1752\,\AA & -- & 0.0693 & Pa$\alpha$ & 1.88\,$\mu$m & -- & 0.283 \\
N\,\textsc{iii}] & 1754\,\AA & -- & 0.0241 & Br$\delta$ & 1.94\,$\mu$m & -- & 0.0157 \\
{[C\,\textsc{iii}]} & 1907\,\AA & -- & 2 & Br$\gamma$ & 2.17\,$\mu$m & -- & 0.0234 \\
C\,\textsc{iii}] & 1909\,\AA & -- & 1.32 & Br$\beta$ & 2.63\,$\mu$m & -- & 0.0372 \\
Mg\,\textsc{ii} & 2796\,\AA & -- & 0.0501 & Br$\alpha$ & 4.05\,$\mu$m & -- & 0.0617 \\
Mg\,\textsc{ii} & 2798\,\AA & -- & 0.002 & {[Ar\,\textsc{vi}]} & 4.53\,$\mu$m & -- & 0.0474 \\
Mg\,\textsc{ii} & 2803\,\AA & -- & 0.0274 & {[Fe\,\textsc{ii}]} & 5.34\,$\mu$m & -- & 4.84 \\
{[O\,\textsc{ii}]} & 3726\,\AA & -- & 1.93 & {[Ar\,\textsc{ii}]} & 6.98\,$\mu$m & -- & 0.228 \\
{[O\,\textsc{ii}]} & 3729\,\AA & -- & 2.17 & Pf$\alpha$ & 7.46\,$\mu$m & -- & 0.0184 \\
{[Ne\,\textsc{iii}]} & 3868\,\AA & -- & 1.06 & {[Ne\,\textsc{vi}]} & 7.65\,$\mu$m & -- & 0.136 \\
{[Ne\,\textsc{iii}]} & 3967\,\AA & -- & 0.321 & {[Ar\,\textsc{v}]} & 7.90\,$\mu$m & -- & 0.0835 \\
H$\epsilon$ & 3970\,\AA & -- & 0.157 & {[Ar\,\textsc{iii}]} & 8.99\,$\mu$m & -- & 0.181 \\
H$\delta$ & 4102\,\AA & 0.29 & 0.255 & {[S\,\textsc{iv}]} & 10.51\,$\mu$m & -- & 1.69 \\
H$\gamma$ & 4340\,\AA & 0.52 & 0.471 & Hu$\alpha$ & 12.37\,$\mu$m & -- & 0.007 \\
{[O\,\textsc{iii}]} & 4363\,\AA & -- & 0.251 & {[Ne\,\textsc{ii}]} & 12.81\,$\mu$m & -- & 0.541 \\
He\,\textsc{i} & 4471\,\AA & -- & 0.0257 & {[Ar\,\textsc{v}]} & 13.10\,$\mu$m & -- & 0.133 \\
He\,\textsc{ii} & 4686\,\AA & 0.33 & 0.284 & {[Ne\,\textsc{v}]} & 14.32\,$\mu$m & -- & 0.882 \\
{[Ar\,\textsc{iv}]} & 4711\,\AA & -- & 0.0713 & {[Ne\,\textsc{iii}]} & 15.55\,$\mu$m & -- & 1.16 \\
{[Ar\,\textsc{iv}]} & 4740\,\AA & -- & 0.0521 & {[Fe\,\textsc{ii}]} & 17.94\,$\mu$m & -- & 0.754 \\
H$\beta$ & 4861\,\AA & 1 & 1 & {[S\,\textsc{iii}]} & 18.71\,$\mu$m & -- & 1.11 \\
{[O\,\textsc{iii}]} & 4959\,\AA & -- & 5.08 & {[Ar\,\textsc{iii}]} & 21.83\,$\mu$m & -- & 0.0122 \\
{[O\,\textsc{iii}]} & 5007\,\AA & -- & 15.2 & {[Ne\,\textsc{v}]} & 24.31\,$\mu$m & -- & 0.983 \\
{[N\,\textsc{ii}]} & 5755\,\AA & -- & 0 & {[Fe\,\textsc{ii}]} & 24.52\,$\mu$m & -- & 0.141 \\
He\,\textsc{i} & 5876\,\AA & -- & 0.0677 & {[O\,\textsc{iv}]} & 25.89\,$\mu$m & -- & 4.35 \\
{[O\,\textsc{i}]} & 6300\,\AA & -- & 1.18 & {[Fe\,\textsc{ii}]} & 25.99\,$\mu$m & -- & 1.69 \\
{[S\,\textsc{iii}]} & 6312\,\AA & -- & 0.0729 & {[S\,\textsc{iii}]} & 33.47\,$\mu$m & -- & 1.52 \\
{[O\,\textsc{i}]} & 6364\,\AA & -- & 0.375 & {[Fe\,\textsc{ii}]} & 35.35\,$\mu$m & -- & 0.389 \\
{[N\,\textsc{ii}]} & 6548\,\AA & -- & 0.524 & {[Ne\,\textsc{iii}]} & 36.00\,$\mu$m & -- & 0.104 \\
H$\alpha$ & 6563\,\AA & 3.88 & 2.85 & {[Fe\,\textsc{ii}]} & 51.28\,$\mu$m & -- & 0.0943 \\
{[N\,\textsc{ii}]} & 6583\,\AA & -- & 1.54 & {[O\,\textsc{iii}]} & 51.80\,$\mu$m & -- & 1.68 \\
He\,\textsc{i} & 6678\,\AA & -- & 0.0186 & {[N\,\textsc{iii}]} & 57.32\,$\mu$m & -- & 0.277 \\
{[S\,\textsc{ii}]} & 6717\,\AA & -- & 0.765 & {[O\,\textsc{iii}]} & 88.33\,$\mu$m & -- & 0.928 \\
{[S\,\textsc{ii}]} & 6731\,\AA & -- & 0.614 & {[N\,\textsc{ii}]} & 121.77\,$\mu$m & -- & 0.0751 \\
{[Ar\,\textsc{iii}]} & 7136\,\AA & -- & 0.24 & {[C\,\textsc{ii}]} & 157.64\,$\mu$m & -- & 0.55 \\
{[O\,\textsc{ii}]} & 7319\,\AA & -- & 0.0169 & {[N\,\textsc{ii}]} & 205.28\,$\mu$m & -- & 0.0224 \\
{[O\,\textsc{ii}]} & 7320\,\AA & -- & 0.0505 &  &  &  &  \\
\hline
\end{tabular}
\end{table*}

The narrow-line grid is close to the Case~B decrement\footnote{Case~B refers to gas that is optically thick to the Lyman lines, so that every Lyman photon is reabsorbed and eventually converted into Balmer and lower-energy photons, at $T_{\rm e} \simeq 10^4$\,K and $n_{\rm e} \sim 10^2\!-\!10^4\,{\rm cm^{-3}}$ \citep[although AGNs generally show higher electron temperature conditions, see e.g.][]{Dors2015,Mazzolari2024}; it is the intrinsic, dust-free Balmer decrement of photoionised nebular gas.}, $\mathrm{H}\alpha/\mathrm{H}\beta=2.85$ at the starting $(\log U, Z)$ grid point \citep{Baker1938,Storey1995,Osterbrock2006}; the broad-line list adopts 3.88, above Case~B, as observed in quasars \citep[e.g.][]{VandenBerk2001,Dong2008} and as expected from optical depth and collisional excitation in the dense BLR \citep[e.g.][]{Netzer1975,Gaskell1982}. Being an average over observed quasars, the broad value may include part of their mean reddening, to which the model adds the polar-dust extinction of each object (see Sect.~\ref{sec:open}). In high-redshift JWST studies broad H$\alpha$ emission serves as the primary observable diagnostic of type-1 AGN activity and virial black-hole masses thanks to its higher luminosity and accessibility in the near-infrared, and high-redshift samples and Little Red Dots frequently exhibit steeper Balmer decrements than local AGN averages \citep[e.g.][]{Onoue2026,deGraaff2026}. However, we choose to retain H$\beta$ as the internal normalisation anchor, because local reverberation-mapping campaigns have calibrated the BLR radius--luminosity relation primarily on H$\beta$, where variability amplitudes are larger and single-epoch virial mass estimators achieve a tighter scatter ($\sim 0.11$\,dex) than H$\alpha$ ($\sim 0.36$\,dex; \citealt{Peterson2004,Bentz2013,DallaBonta2025}).

\subsection{Absolute normalisation}
\label{sec:norm}

The lines are tied to the ionising continuum of the disk through its monochromatic continuum luminosity at Ly$\alpha$:
\begin{equation}
  {L({\rm H}\beta) = C\,\frac{\lambda L_\lambda(1216\,\text{\AA})}{N_{1216}(\log U, Z)},}
  \label{eq:anchor}
\end{equation}
where $\lambda L_\lambda(1216\,\text{\AA})$ is the intrinsic disk continuum of the \texttt{skirtor2016} model, $N_{1216}$ the ratio of the incident $\lambda F_\lambda$ at 1216\,\AA\ to the H$\beta$ flux in each model of the narrow-line grid, and $C$ the covering factor of the line-emitting gas. Rather than integrating the extreme-UV ionising photon rate $Q(\mathrm{H})$ directly on the SED grid for each model, Eq.~(\ref{eq:anchor}) exploits the exact \textsc{Cloudy} mapping between incident $\lambda F_\lambda(1216\,\text{\AA})$ and $Q(\mathrm{H})$ encoded in $N_{1216}(\log U, Z)$, tying the lines to a single monochromatic disk luminosity. The luminosity of each line is $L_{\rm line}=L({\rm H}\beta)\,w_{\rm line}$ (narrow) or $f_{\rm BLR}\,L({\rm H}\beta)\,w_{\rm line}$ (broad), with $w$ the tabulated strengths and $f_{\rm BLR}$ the visibility of the BLR (Sect.~\ref{sec:orientation}). The photoionisation normalisation sets a single baseline $L({\rm H}\beta)$ for both components at $s=1$ rather than introducing a separate BLR covering-factor parameter into the CIGALE grid; real type-1 AGNs often exhibit stronger broad than narrow Balmer emission, which is then absorbed by the post-fit scaling factor $s$ (Sect.~\ref{sec:balmer_scale}).

\begin{figure}
\centering
\includegraphics[width=\columnwidth]{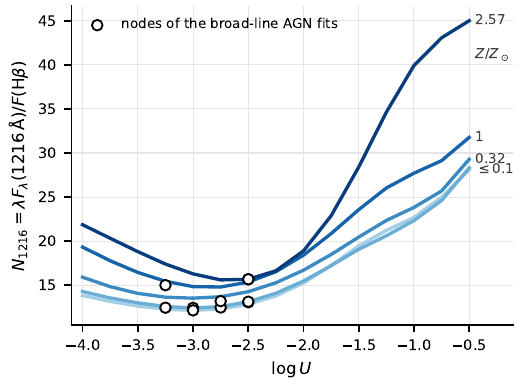}
\caption{Ratio $N_{1216}$ of the incident continuum at Ly$\alpha$ to H$\beta$ in the narrow-line grid (Eq.~\ref{eq:anchor}), against $\log U$, for five metallicities (0.016 and $0.1\,Z_\odot$ nearly coincide). Open circles: the $(\log U, Z)$ grid points chosen by the reference fits of the ten broad-line AGNs (Sect.~\ref{sec:balmer}), all at $\log U=-3.25$ to $-2.5$, near the minimum of $N_{1216}$, where a given disk produces the most line emission.}
\label{fig:norm}
\end{figure}

Over the grid $N_{1216}$ ranges from 12 to 45 (Fig.~\ref{fig:norm}): it has a minimum near $\log U=-3$, grows by a factor of two to three towards high ionisation, and by up to $80\%$ from the lowest to the highest metallicity. In practice, at fixed disk luminosity and $C$, the predicted intrinsic H$\beta$ (and total AGN emission-line) luminosity varies by nearly a factor of four across the $(\log U, Z)$ grid (peaking around $\log U\simeq -3$), so that the total line emission responds physically to the state of the gas rather than tracing only dust re-emission. As a default setup we adopt $C=0.1$ \citep[e.g.][]{Netzer1990,Richardson2014,Naddaf2024}, and tie the line emission to the disk Ly$\alpha$ continuum through Eq.~(\ref{eq:anchor}). As an alternative normalisation option (retained for compatibility with earlier empirical calibrations and preliminary runs, e.g.\ \citealt{Rodighiero2026}), the module also supports anchoring the line luminosities to the mid-infrared emission of the dusty torus in the $20.8\!-\!26.1\,\mu\mathrm{m}$ band (Appendix~\ref{app:tech} and Table~\ref{tab:ini_params}). However, an overall rescaling of the total AGN emission-line luminosity (whether by varying $C$ or by choosing a different anchor) scales all permitted and forbidden transitions together; as shown in Sect.~\ref{sec:balmer}, this cannot reconcile the specific deficit observed in the broad Balmer lines without overpredicting the forbidden lines.
%We adopt $C=0.1$; tripling it raises the summed $\chi^2$ of the broad-line AGNs (see Sect.~\ref{sec:balmer}). 
Two conventions enter Eq.~(\ref{eq:anchor}). As the other intrinsic quantities of the module, $\lambda L_\lambda(1216\,\text{\AA})$ refers to the disk seen at $i=30^\circ$, about twice its average over all directions, so that $C=0.1$ corresponds to $C\simeq 0.2$ for an isotropic disk. Because the SKIRTOR disk emission is anisotropic, Eq.~(\ref{eq:anchor}) implicitly assumes an effective angle-averaged covering factor referenced to $i=30^\circ$, folding any polar versus equatorial anisotropy in the gas distribution into the effective $C$ and the post-fit factor $s$. Furthermore, $N_{1216}$ is computed for the $\alpha_{\rm ox}=1.4$ power-law continuum of the photoionisation grid, whereas the disk of our fits is that of \citet{Schartmann2005}: integrating the ionising photon rate above 13.6\,eV ($\lambda \le 91.2\,\mathrm{nm}$), we find $Q(\mathrm{H})/\lambda L_\lambda(1216\,\text{\AA}) = 4.31\times 10^{17}\,{\rm phot\,J^{-1}}$ for the \citet{Schartmann2005} disk ($1\!-\!91.2\,\mathrm{nm}$) against $2.92\times 10^{17}\,{\rm phot\,J^{-1}}$ for a pure $F_\nu\propto\nu^{-1.4}$ power law, a factor of $1.48$ higher in \citet{Schartmann2005}. Anchoring via the power-law $N_{1216}$ thus systematically underpredicts the ionising budget of the \citet{Schartmann2005} disk by $\sim 50\%$, introducing a constant global offset that is degenerate with $C$ (and absorbed into $s$ for the broad Balmer lines).

\subsection{Post-fit iteration: broad amplitude, broad width and narrow ratios}
\label{sec:balmer_scale}

In real AGNs, the broad-line region spans a wide diversity of physical conditions, including stratified multi-cloud densities, column densities, optical-depth and radiative-transfer effects, covering factors, and shapes of the ionising continuum. Such a variety remains degenerate in single-zone photoionisation templates \citep[e.g.][]{Korista2004,Devereux2018,Czerny2019,Kuhn2024}, producing a known 0.3 to 0.5\,dex scatter of continuum-to-line ratios in individual objects \citep[e.g.][]{Gandhi2009,Pennell2017,Duras2020}. Furthermore, in type-1 AGNs the broad Balmer lines are usually several times stronger than the narrow ones \citep[e.g. about eight times in H$\alpha$ in GS-9209;][]{Carnall2023}.

To absorb this object-to-object physical diversity of BLR conditions without adding further dimensions to the model grid, which would also dramatically increase the computational time, we introduce a multiplicative factor $s$ applied to the broad H$\alpha$, H$\beta$, H$\gamma$ and H$\delta$ complex: $L_{\rm line}=s\,f_{\rm BLR}\,L({\rm H}\beta)\,w_{\rm line}$. $s$ is initialised to 1.0 and re-determined after a first fit, as follows. 

(i) For each object, we take the best-fit total model spectrum $m$ and split it into the broad Balmer line complex $b$ (H$\alpha$, H$\beta$, H$\gamma$, and H$\delta$) and the remaining non-broad-Balmer model spectrum $r=m-b$ (stellar and AGN continua, host nebular emission, and all other AGN lines), so that $d_j-r_j$ is the observed residual flux attributable to broad Balmer emission. Here the index $j$ runs over all observed photometric and spectroscopic pseudo-filter bands (with $b_j\neq 0$ only in bands overlapping the four broad Balmer lines). Holding $r$ fixed, we solve in closed form for a single linear scaling factor $x$ of $b$:
\begin{equation}
  \begin{gathered}
  x = \max\!\left(0,\ \frac{\sum_j b_j\,(d_j-r_j)/\sigma_j^2}
                      {\sum_j b_j^2/\sigma_j^2}\right),\\
  \sigma_x = \Big(\sum_j b_j^2/\sigma_j^2\Big)^{-1/2},
  \end{gathered}
\label{eq:x}
\end{equation}
where $\sigma_j^2$ includes the fractional model error of the fit. To update the narrow ratios and broad width sequentially: first, holding the continuum and broad width fixed, we recompute the narrow lines (and the associated $N_{1216}$ normalisation of Eq.~\ref{eq:anchor}, which also rescales the broad lines) at all 345 $(\log U, Z)$ grid points and evaluate Eq.~(\ref{eq:x}) at each point; second, at the selected $(\log U, Z)$ grid point, we redraw the broad lines across ${\rm FWHM}_{\rm BLR}=1000$ to $8000\,{\rm km\,s^{-1}}$ in steps of $250\,{\rm km\,s^{-1}}$, re-solving Eq.~(\ref{eq:x}) for $x$ at every width. A width or $(\log U, Z)$ grid point different from the fitted one is adopted when it lowers $\chi^2$ by more than 1 (the formal $1\sigma$ threshold for a single degree of freedom, filtering out noise fluctuations; the grid points are not individually constrained, Sect.~\ref{sec:open}). To quantify the statistical uncertainty on ${\rm FWHM}_{\rm BLR}$ without artificial zero-width collapse on the $250\,{\rm km\,s^{-1}}$ grid, the post-fit routine locally refines the $\chi^2({\rm FWHM}_{\rm BLR})$ profile in $25\,{\rm km\,s^{-1}}$ steps around the minimum and the $\Delta\chi^2=1$ brackets, returning the continuous profile minimum and linearly interpolated $1\sigma$ ($\Delta\chi^2=1$) interval (clamped to $[1000, 8000]\,{\rm km\,s^{-1}}$ and conditioned on the fixed best-fit continuum and narrow-line model).

(ii) Since the initial fit may have compensated weak Balmer lines by artificially boosting other components (e.g. a young stellar population), any object whose post-fit solution ($x$, width, and $(\log U, Z)$ grid point) lowers $\chi^2$ by more than 4 (or $|x-1|>2\sigma_x$ for the amplitude alone) is refitted on the CIGALE grid with the updated factor $s\leftarrow s\,x$, width, and $(\log U, Z)$ grid point held fixed. On the new best-fit model, step~(i) is evaluated again; this outer loop repeats until the updated post-fit parameters lower $\chi^2$ by less than 1, or after at most three iterations (all fits in this work converged within one to three iterations). Each iteration costs one run of the CIGALE grid, and final Bayesian physical parameters come from the last refit (with $s$, width, and $(\log U, Z)$ fixed, so their uncertainties are not propagated into the Bayesian host and AGN continuum parameters, while conditional $1\sigma$ uncertainties on $x$ and ${\rm FWHM}_{\rm BLR}$ are reported at every iteration). Since $N_{1216}$ enters the normalisation, the $(\log U, Z)$ grid point is set by the total emission-line luminosity as well as by the line ratios, and is not a physical measurement of $\log U$ and $Z$ (Sect.~\ref{sec:open}). An optional diagnostic mode that also rescales the narrow Balmer lines ($s_{\rm nlr}$) is described in Appendix~\ref{app:diagnostics}; it is disabled by default because it breaks the photoionisation line ratios.

\subsection{Orientation}
\label{sec:orientation}

\begin{figure}
\centering
\includegraphics[width=\columnwidth]{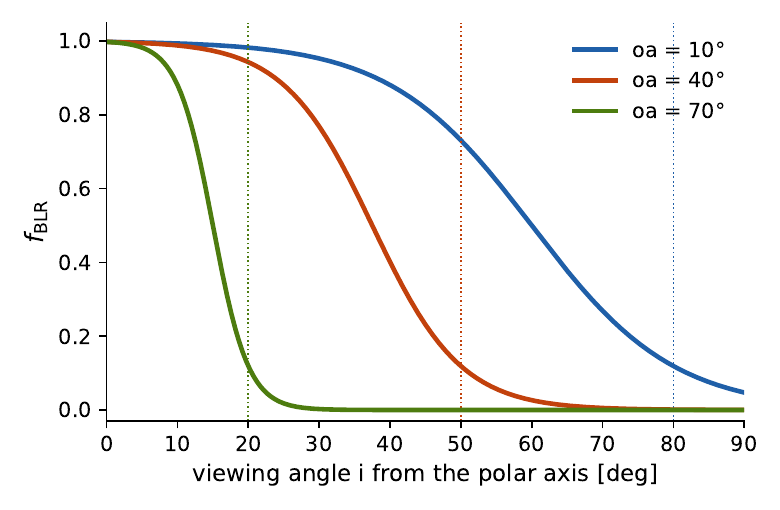}
\caption{Weight of the broad lines, Eq.~(\ref{eq:fblr}), against the viewing angle for three half-opening angles of the torus. The dotted lines mark the rim of the torus, $i=90^\circ-oa$; beyond it the broad lines receive no polar-dust extinction.}
\label{fig:fblr}
\end{figure}

\texttt{skirtor2016} is parametrised by the half-opening angle of the torus, $oa$, and the viewing angle $i$ from the polar axis; $i\le90^\circ-oa$ is a type-1 view. The NLR is visible at every orientation, while the BLR lies inside the torus; to represent partial obscuration through a clumpy torus without introducing extra geometric parameters, we adopt a phenomenological smooth transition for the BLR visibility (distinct from the angular dependence of the SKIRTOR accretion-disk continuum):
\begin{equation}
  f_{\rm BLR}(i,oa) = \frac{1}{2}
  \left[1-\tanh\!\left(k\,\frac{i-i_{\rm c}}{i_2-i_1}\right)\right],
  \qquad
  \begin{aligned}
    i_1 &= \tfrac{1}{2}(90^\circ-oa),\\
    i_2 &= 90^\circ-oa,
  \end{aligned}
  \label{eq:fblr}
\end{equation}
with $i_{\rm c}=(i_1+i_2)/2$ and $k=2$, clipped to $[0,1]$ (illustrated in Fig.~\ref{fig:fblr} for three torus opening angles). $f_{\rm BLR}$ is 0.95 at $i=30^\circ$ for $oa=10^\circ$, 0.5 at $i_{\rm c}$ (three quarters of the way from the pole to the rim, $60^\circ$ for $oa=10^\circ$), 0.12 at the rim, and a few per cent ten degrees beyond it. Type-1 views therefore do not always see the whole BLR, and type-2 views just beyond the rim keep a few per cent of the broad-line flux, without polar-dust extinction, which is applied only when the disk is visible. As shown in Sect.~\ref{sec:open}, shifting the transition sharply to the torus rim ($f_{\rm BLR}=1$ for all type-1 views) leaves the final iterated fits unchanged on average (median $\Delta\chi^2\sim 0$, with individual changes of up to $\pm46$), because $s$ absorbs the exposed fraction.

\subsection{Extinction}
\label{sec:ext}

The broad lines share the line of sight of the disk and therefore its polar-dust reddening ($E(B-V)$ of the AGN component for a type-1 view, none otherwise), evaluated at the line centre. Because the narrow lines are produced on scales much larger than the torus, their reddening is some combination of host and polar dust. Three prescriptions are implemented: (i) a fraction $0\le f_{\rm NLR,ext}\le1$, in magnitudes, of the polar-dust reddening, for type-1 views only; (ii) the host attenuation of the nebular lines, at every orientation; (iii) both screens at every orientation (see Appendix~\ref{app:tech}). After thorough testing, we choose to keep (iii) as the default configuration (see Sect.~\ref{sec:open} for further discussion). %We point out that the line luminosities reported in output are always intrinsic.

\subsection{Line profiles and flux conservation}
\label{sec:profiles}

Lines are modelled as Gaussians with two intrinsic FWHM values for the broad and narrow components (while individual AGN populations can exhibit Lorentzian or exponential broad-line wings at higher spectral resolution, such profile differences are largely washed out at NIRSpec prism resolution, see Sect.~\ref{sec:open}). CIGALE builds every SED on the union of the wavelength grids of its modules; around the Balmer lines with low-resolution stellar templates (such as the \citet{BC03} \texttt{lr} models used here), this grid is sampled every 1--2\,nm ($R\simeq250\!-\!650$; high-resolution stellar libraries such as \texttt{BC03} \texttt{hr} offer finer sampling, though still coarser than narrow lines). Thus, a $500\,{\rm km\,s^{-1}}$ line (1.1\,nm at H$\alpha$) is actually narrower than one bin, and a $5000\,{\rm km\,s^{-1}}$ line only spans five to ten bins: sampling the Gaussian at the grid points would make even the integrated flux depend on the line position, while putting the flux in one bin would simply give the line the width of the bin. To cope with this, we insert 15 points across $\pm4\sigma$ of every line in a single pass before any line is added (whereas relying on CIGALE's automatic grid merging inside \texttt{SED.add\_contribution()} once per line would trigger 129 grid merges and full-SED re-interpolations per model) and integrate the Gaussian analytically over each bin:
\begin{equation}
  L_j = \frac{L_{\rm line}}{2}
  \left[
    \mathrm{erf}\!\left(\frac{\lambda_{j+1/2}-\lambda_0}{\sqrt{2}\,\sigma}\right)
    -\mathrm{erf}\!\left(\frac{\lambda_{j-1/2}-\lambda_0}{\sqrt{2}\,\sigma}\right)
  \right],
  \label{eq:erf}
\end{equation}
so that $\sum_j L_j=L_{\rm line}$ to machine precision for any sampling. BLR and NLR contributions are stored separately in the output. 

We note a technical distinction with CIGALE's stellar \texttt{nebular} module: \texttt{nebular} both adds stellar emission lines to the SED spectrum and records their integrated fluxes in CIGALE's internal \texttt{sed.lines} dictionary, whereas our AGN lines are added directly onto the model SED spectrum without populating \texttt{sed.lines}. Consequently, AGN lines enter all broad-band photometric filters and spectroscopic pseudo-filters self-consistently alongside the stellar nebular lines, while standalone tabulated \texttt{line.*} observables in an input catalogue read \texttt{sed.lines} and remain restricted to the stellar \texttt{nebular} component.

%-------------------------------------------------------------------
\subsection{Fitting at instrument resolution}
\label{sec:lsf}

\begin{figure}
\centering
\includegraphics[width=\columnwidth]{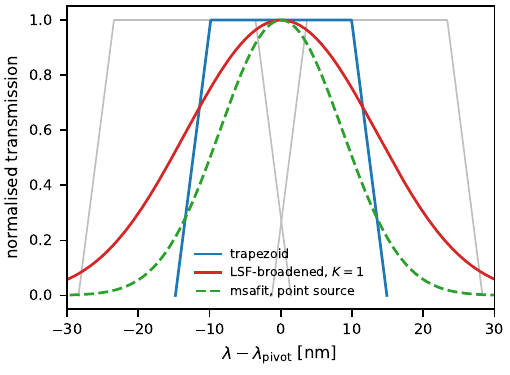}
\caption{Transmission of the pseudo-filter centred at $3.0\,\mu$m, normalised to its peak: the original trapezoid (blue), the same band broadened to the nominal instrumental LSF (red), and the band built from the LSF measured with \texttt{msafit} for a point source (green, dashed). The grey curves are the two neighbouring trapezoids, which show that consecutive bands overlap: the pixel spacing is $\lambda/2.2R$ while the base is $\lambda/R$.}
\label{fig:filters}
\end{figure}

For the NIRSpec prism, CIGALE-spec turns the spectrum into 512 photometric points through one pseudo-filter per pixel: a trapezoid with base $b=\lambda/R$ and flat top $t=2\lambda/3R$. This smooths the model to roughly the instrument resolution, which is sufficient for the continuum, but not for lines narrower than the resolution element. The second moment of the trapezoid,
\begin{equation}
  \sigma_{\rm trap} = \sqrt{\frac{b^2+t^2}{24}}
  = \sqrt{\frac{13}{216}}\,\frac{\lambda}{R} = 0.245\,\frac{\lambda}{R},
\end{equation}
is smaller than the $\sigma_{\rm LSF}=0.425\,\lambda/R$ of a Gaussian of ${\rm FWHM}=\lambda/R$. As a result, model lines are too narrow by a factor of 1.7, with too little flux in the wings. In addition, pixels are $\lambda/2.2R$ apart, so each trapezoid is 2.2 pixels wide at the base and 1.47 at the top (Fig.~\ref{fig:filters}), and the summed transmission oscillates between 1.55 at a pixel centre and 2.0 halfway between pixels: the flux collected from an unresolved line changes by $\sim$$25\%$ with its sub-pixel position.

Both issues can be solved by comparing model and data at the resolution of the data. Convolving every model with the LSF on grids of millions of models is unnecessary, since for a linear operator the convolution can be moved to the response:
\begin{equation}
  \int (m * G)\,T\,{\rm d}\lambda = \int m\,(T * G)\,{\rm d}\lambda .
  \label{eq:equiv}
\end{equation}
We thus broaden the 512 pseudo-filters once, when the filter database is built, with
a Gaussian of
\begin{equation}
  \sigma_{\rm extra}^2 = \sigma_{\rm LSF}^2 - \sigma_{\rm trap}^2 ,
  \label{eq:topup}
\end{equation}
so that the result has the second moment of the LSF, and keep the pivot wavelength of the trapezoid (that of the broadened band differs from it by at most 0.15\,nm, $0.35\%$ of the band base)\footnote{The broadened set is stored under its own name, so earlier fits remain reproducible; using it requires only a change of band names in the catalogue and configuration.}. The LSF width is written as ${\rm FWHM}_{\rm LSF}=\lambda/[K\,R(\lambda)]$, with $R(\lambda)$ the tabulated resolving power and $K$ a single scale factor ($K=1$: tabulated curve). The broadened bands are wider, so the integration involves more wavelength points and the run time on full grids grows by a factor of $1.8\!-\!1.9$, far less than an explicit convolution of every model would cost.

We tested the Gaussian shape and the tabulated width with \texttt{msafit} \citep{deGraaff2024}, a forward model of the NIRSpec micro-shutter assembly, by dispersing a monochromatic comb through one shutter for a point source and for a uniformly illuminated shutter. The profile is Gaussian within our accuracy: the flux beyond $3\sigma$ is $0.0028$ for a point source, against $0.0027$ for a Gaussian, with no trend over $0.5\!-\!5.4\,\mu$m. The width, however, differs from the tabulated one: the simulated-to-tabulated resolving power is $1.3\!-\!2.2$ (median 1.77, decreasing above $3\,\mu$m) for a point source and $1.0\!-\!1.5$ (median 1.38) for a uniform shutter, as expected if the tabulated curve refers to a resolution element of 2.2 pixels. We choose to adopt the tabulated curve ($K=1$), which is broader than both \texttt{msafit} profiles and may therefore absorb part of the intrinsic line width; Sect.~\ref{sec:effect} tests this choice on the data; however, the
\texttt{msafit} curves are distributed with the code.

%-------------------------------------------------------------------
\section{Validation on JWST data}
\label{sec:valid}

To assess the performance of the new implementation, we run a set of tests on a sample of JWST sources with available public spectro-photometric data and well-known properties. We focus our validation on low-resolution ($R\sim 30\!-\!300$) NIRSpec prism spectra rather than medium- or high-resolution gratings for two reasons. First, the prism provides uninterrupted wavelength coverage from $0.6$ to $5.3\,\mu$m in a single observation, whereas obtaining high signal-to-noise continua with medium- or high-resolution gratings (critical to disentangle old stellar populations from AGN emission cleanly) requires very demanding integration times across multiple disperser configurations; the prism is therefore the primary spectroscopic mode in JWST surveys for panchromatic SED fitting where stellar continua, Balmer breaks, dust attenuation, and emission lines must be modelled simultaneously. Second, the prism constitutes the most severe regime for instrumental LSF convolution and broad/narrow line blending; validating the method under these conditions ensures its robustness when applied to higher-resolution grating spectra.

\begin{table*}
\caption{The sample of 16 JWST targets at $z=3.2\!-\!7.3$ %(and EGS-z11-R0) 
and the parameters of their reference fits.}
\label{tab:sample}
\centering\small
\setlength{\tabcolsep}{1.8pt}
\begin{tabular}{llccccccrr}
\hline\hline
Target & Category & $z$ & $\log(M_\star/{\rm M}_\odot)$ & $f_{\rm AGN}$ & $E(B-V)_{\rm AGN}$ & $s_{\rm broad}$ & ${\rm FWHM}_{\rm BLR}$ & $\chi^2_{\rm ref}$ & $\chi^2_\nu$ \\
 & & & & & & & (${\rm km\,s^{-1}}$) & & \\
\hline
\multicolumn{10}{l}{\emph{Broad-line AGNs (\citealt{Taylor2025}; \citealt{Juodzbalis2026})}} \\[2pt]
J26~2285   & BLAGN (Type 2) & 3.240 & 8.79$\pm$0.02 & 0.10$\pm$0.00 & 0.03$\pm$0.00 & 63.7$^*$ & 1000 [1000--1208] & 599.2 & 1.44 \\
J26~18276  & BLAGN (Type 1) & 5.233 & 8.12$\pm$0.04 & 0.45$\pm$0.10 & 0.87$\pm$0.27 & 5.49 & 1000 [1000--1101] & 363.8 & 0.99 \\
J26~28818  & BLAGN (Type 1) & 6.678 & 8.32$\pm$0.02 & 0.95$\pm$0.00 & 2.00$\pm$0.00 & 2.53 & 1750 [1729--2109] & 524.4 & 1.36 \\
J26~40132  & BLAGN (Type 1) & 5.930 & 8.27$\pm$0.02 & 0.95$\pm$0.00 & 2.00$\pm$0.00 & 1.59 & 2750 [2568--3061] & 597.9 & 1.45 \\
J26~44683  & BLAGN (Type 1) & 3.663 & 8.56$\pm$0.02 & 0.10$\pm$0.00 & 0.30$\pm$0.00 & 7.81 & 1000 [1000--1307] & 836.5 & 2.03 \\
T25~16713  & BLAGN (Type 1) & 3.670 & 10.17$\pm$0.02 & 0.10$\pm$0.00 & 0.30$\pm$0.00 & 1.20 & 7500 [6237--7931] & 778.1 & 1.87 \\
T25~16851  & BLAGN (Type 1) & 5.268 & 8.01$\pm$0.02 & 0.95$\pm$0.00 & 1.00$\pm$0.00 & 0.78 & 5000 [3074--6292] & 436.8 & 1.08 \\
T25~33303  & BLAGN (Type 1) & 4.542 & 8.43$\pm$0.09 & 0.90$\pm$0.01 & 2.00$\pm$0.00 & 4.04 & 2500 [2225--2647] & 309.1 & 0.81 \\
T25~48171  & BLAGN (Type 1) & 4.966 & 9.45$\pm$0.04 & 0.95$\pm$0.00 & 1.00$\pm$0.00 & 2.27 & 2750 [2686--3088] & 443.6 & 1.13 \\
T25~101643 & BLAGN (Type 1) & 3.964 & 8.50$\pm$0.02 & 0.25$\pm$0.00 & 1.00$\pm$0.00 & 5.07 & 1000 [1000--1138] & 379.3 & 0.95 \\[2pt]
\hline
\multicolumn{10}{l}{\emph{Quiescent galaxies (\citealt{Merlin2025})}} \\[2pt]
M25~36729 (GS-9209) & Quiescent (known AGN) & 4.660 & 10.69$\pm$0.02 & 0.10$\pm$0.00 & 0.30$\pm$0.00 & 1.27 & 5000 [3699--8000] & 330.7 & 0.81 \\
M25~45474           & Quiescent (X-ray AGN) & 3.230 & 10.95$\pm$0.02 & 0.50$\pm$0.00 & 0.30$\pm$0.00 & 10.0 & 8000 [6300--8000] & 242.3 & 0.58 \\
M25~46683           & Quiescent (ZF-UDS-7329) & 3.210 & 11.25$\pm$0.02 & 0.05$\pm$0.00 & 0.30$\pm$0.01 & 1.00 & 5000 & 219.7 & 0.54 \\
M25~79522           & Quiescent             & 4.900 & 10.85$\pm$0.02 & 0.31$\pm$0.18 & 0.84$\pm$0.51 & 1.00 & 5000 & 149.4 & 0.36 \\
M25~95085           & Quiescent             & 4.620 & 10.99$\pm$0.02 & 0.09$\pm$0.03 & 0.35$\pm$0.27 & 1.00 & 5000 & 297.0 & 0.76 \\
M25~117643          & Quiescent (RUBIES-UDS-QG-z7) & 7.290 & 10.00$\pm$0.02 & 0.20$\pm$0.25 & 1.10$\pm$0.78 & 1.00 & 5000 & 618.3 & 1.52 \\[2pt]
%\hline
%\multicolumn{10}{l}{\emph{High-$z$ test object (\citealt{Rodighiero2026}; Sect.~\ref{sec:z11})}} \\[2pt]
%EGS-z11-R0          & Dusty galaxy          & 11.440 & 9.42$\pm$0.13 & 0.09$\pm$0.09 & 0.23$\pm$0.52 & 1.00 & 5000 & 179.9 & 0.48 \\[2pt]
\hline
\end{tabular}
\tablefoot{Physical and best-fit parameters of the reference models (Sect.~\ref{sec:overview_results}). $M_\star$, $f_{\rm AGN}$ and $E(B-V)_{\rm AGN}$ are Bayesian estimates with their (statistical) standard deviations, which are 0.00 where the likelihood is dominated by a single grid point; $s_{\rm broad}$, ${\rm FWHM}_{\rm BLR}$ and $\chi^2$ refer to the best model. $M_\star$ assumes a \citet{Chabrier2003} IMF; $f_{\rm AGN}$ is the AGN fraction of the total infrared dust luminosity; $E(B-V)_{\rm AGN}$ is the polar dust reddening (in mag); $s_{\rm broad}$ and ${\rm FWHM}_{\rm BLR}$ are the broad Balmer line rescaling factor and discrete line width, followed in brackets by the conditional $1\sigma$ ($\Delta\chi^2=1$) profile-likelihood interval on $[1000,8000]\,{\rm km\,s^{-1}}$ from the final iteration (Sect.~\ref{sec:balmer_scale}); $\chi^2_{\rm ref}$ and $\chi^2_\nu$ are the total and reduced chi-squares. Type 1 and 2 refer to the viewing angle of the best fit. Where $s_{\rm broad}=1.00$ and ${\rm FWHM}_{\rm BLR}=5000\,{\rm km\,s^{-1}}$ the object was not iterated and both keep their starting values. $^*$In J26~2285, fitted edge-on, the visible BLR fraction is $f_{\rm BLR}=0.05$, so $s_{\rm broad}=63.7$ yields an effective broad line flux comparable to the other objects.}
\end{table*}

\begin{table*}
\caption{Fit quality ($\chi^2$) and progression across model configurations.}
\label{tab:models}
\centering\footnotesize
\setlength{\tabcolsep}{2.4pt}
\begin{tabular}{llccccc}
\hline\hline
Configuration & Description & \multicolumn{2}{c}{Broad-line AGNs ($N=10$)} & \multicolumn{2}{c}{Quiescent galaxies ($N=6$)} & $\chi^2_\nu$ range \\
 & & $\sum\chi^2$ & Med. $\Delta\chi^2$ & $\sum\chi^2$ & Med. $\Delta\chi^2$ & (Sample) \\
\hline
(a) AGN lines off & AGN continuum only (public CIGALE) & 7363.2 & baseline & 1706.1 & baseline & 0.39--2.45 \\
(b) Original trapezoids & As (c), trapezoids without LSF & 7165.8 & $+60.1$ [$+9\%$] & 1940.4 & $+5.8$ [$+3\%$] & 0.38--2.70 \\
(c) AGN lines, unscaled & LSF bands, $s=1$, starting width and $(\log U, Z)$ grid point & 6347.0 & $-77.0$ [$-12\%$] & 1901.4 & $+20.1$ [$+8\%$] & 0.36--2.36 \\
(d) Amplitude only & Broad Balmer $s$ iterated ($5000\,{\rm km\,s^{-1}}$) & 6042.6 & $-21.2$ [$-4\%$]$^\dagger$ & 1882.5 & $0.0$ [$0\%$] & 0.36--2.23 \\
(e) Reference fits & Broad $s$, FWHM, narrow $(\log U, Z)$ grid point iterated & 5268.6 & $-101.1$ [$-15\%$] & 1857.4 & $0.0$ [$0\%$] & 0.36--2.03 \\
(f) Dual Balmer scaling & Broad and narrow Balmer factors iterated & 5528.7 & $-73.1$ [$-13\%$]$^\ddagger$ & 1901.4 & $0.0$ [$0\%$] & 0.36--2.16 \\
\hline
\end{tabular}
\tablefoot{All configurations except (b) use the LSF-broadened pseudo-filters; (a) has \texttt{add\_lines}$\,=0$. Summed $\chi^2$ over the 10 broad-line AGNs and the 6 quiescent galaxies; $\chi^2_\nu$ range over all 16. Med.\ $\Delta\chi^2$: per-object median of $\chi^2-\chi^2_{\rm (c)}$, and in brackets the median of the same difference relative to $\chi^2_{\rm (c)}$; for row (b) the median gain of (c) over (b), relative to $\chi^2_{\rm (b)}$, with reversed sign; for row (c), $\chi^2_{\rm (c)}-\chi^2_{\rm (a)}$ relative to $\chi^2_{\rm (a)}$. Objects that are not iterated keep their value of (c). $^\dagger$Over the seven AGNs with a significant deficit (Sect.~\ref{sec:balmer}): $-40.7$ ($-6.4\%$). The edge-on J26~2285 also passes the threshold and is iterated ($s=23.4$, $\Delta\chi^2=-11.7$); with it, $-35.0$ ($-5.9\%$) over eight. $^\ddagger$Over the nine rescaled AGNs: $-73.4$ ($-14.6\%$).}
\end{table*}

\subsection{Sample, setup and overview of the results}
\label{sec:overview_results}

The sample comprises 16 objects with NIRCam photometry and a NIRSpec prism spectrum: 10 broad-line AGNs at $z=3.2\!-\!6.7$ from \citet[][T25]{Taylor2025} and \citet[][J26]{Juodzbalis2026}, and six quiescent galaxies at $z=3.2\!-\!7.3$ from \citet[][M25]{Merlin2025}, including the redshift record-holder of \citet{Weibel2025} at $z=7.29$, the discussed ZF-UDS-7329 \citep{Nanayakkara2024,Glazebrook2024}, and two objects with known AGN signatures. %We also examine EGS-z11-R0 at $z=11.44$ \citep{Rodighiero2026}. 
We use the photometric data from ASTRODEEP-JWST \citep{Merlin2024}, which includes the HST ACS, WFC3/IR and NIRCam bands; we use their \texttt{apopt} total fluxes. The corresponding spectra, matched with a RA-DEC cross-correlation, are the V3 \texttt{msaexp} reductions of the DAWN JWST Archive\footnote{\url{https://dawn-cph.github.io/dja/}}.

We build the CIGALE-spec model grid using a non-parametric continuity star formation history with seven lookback time bins \citep{Leja2019,Ciesla2023}, \citet{BC03} stellar populations with \citet{Chabrier2003} IMF, nebular emission \citep{Inoue2011,Boquien2019}, attenuation with \citet{Calzetti2000} law modified as in \citet{Noll2009}, and THEMIS dust emission \citep{Jones2017}. For the AGN, we set $oa\in\{10,40,70\}^\circ$ and $i\in\{30,60,90\}^\circ$, split into five sub-grids (totalling $3.88\times 10^6$ models per redshift; Sect.~\ref{sec:cost}); polar dust $E(B-V)=0.03\!-\!2$\,mag, $f_{\rm AGN}=0.05\!-\!0.98$, starting line widths at 500 and $5000\,{\rm km\,s^{-1}}$ (the broad width is then iterated), the narrow-line grid at its starting $(\log U, Z)$ grid point, $C=0.1$, and narrow-line prescription (iii) with $f_{\rm NLR,ext}=0$, 0.5 or 1. A 10\% error is added in quadrature to every band; all $\chi^2$ values and error bars include it. We retain CIGALE's default \texttt{redshift\_decimals}$\,=2$ across the validation sample and test the impact of finer redshift rounding (\texttt{redshift\_decimals}$\,=3$) on line fitting in Appendix~\ref{app:verif}. 

In the following analysis of the results, we consider the  Bayesian estimates (likelihood-weighted mean and standard deviation; \citealt{Boquien2019}), except for the mass-weighted stellar age and the stellar $E(B-V)$, for which only the best-model value was computed (because they were omitted from the \texttt{variables} output list in \texttt{pcigale.ini} during the production runs); $\chi^2$, the spectra models and the post-fit quantities ($s$, broad width and narrow $(\log U, Z)$ grid point) also refer to the best model. The Bayesian errors are statistical only, and do not include the uncertainty of the post-fit quantities, which are held fixed in the last refit. To compare model variants that differ in the number of free parameters $\Delta k$, we also evaluate the Bayesian Information Criterion difference $\Delta\mathrm{BIC}=\Delta\chi^2+\Delta k\ln N$ (where $N\simeq 400$ is the number of bands per object, so $\ln N\simeq 6.0$).

Table~\ref{tab:sample} presents the sample properties and reference fit parameters, while Table~\ref{tab:models} compares the fit quality progression across model variants; complete spectral fits and individual $\chi^2$ statistics are given in Appendix~\ref{app:fits}.
In the broad-line AGNs, the reference fits achieve $\chi^2_\nu=0.81\!-\!2.03$. Nine of the ten are fitted with type-1 orientations, whereas J26~2285 is fitted edge-on ($i=90^\circ$). In SKIRTOR, $f_{\rm AGN}$ is defined over the total infrared dust luminosity (which is not directly constrained here because observations stop at rest-frame near-infrared wavelengths; CIGALE also allows setting \texttt{lambda\_fracAGN} to an optical window, and we additionally report the rest-frame 350--800\,nm AGN continuum share below); $f_{\rm AGN}$ spans most of the grid ($0.10\!-\!0.95$), and the six objects with $f_{\rm AGN}=0.45\!-\!0.95$ have heavily reddened disks ($E(B-V)_{\rm AGN}=0.9\!-\!2.0$\,mag). Before the post-fit iteration, the models fall short of the broad Balmer peaks in seven of the ten (Sect.~\ref{sec:balmer}).
In the quiescent galaxies, the fits yield $\chi^2_\nu=0.36\!-\!1.52$ with quenched star formation ($\mathrm{SFR}=0$), stellar masses $\log(M_\star/{\rm M}_\odot) = 10.0\!-\!11.3$, and mass-weighted ages of $0.2\!-\!1.0$\,Gyr. Their weak lines are given to a type-1 AGN component ($f_{\rm AGN}\le0.50$, contributing $\le3\%$ of the rest-frame 350--800\,nm continuum). The two objects with known AGN signatures, GS-9209 (M25~36729, broad H$\alpha$; \citealt{Carnall2023}) and the X-ray source M25~45474, prefer type-1 views by $\Delta\chi^2=25$ and 16 before the post-fit iteration, M25~46683 by 21, the others by $\le11$.\footnote{We remind that in Gaussian likelihood statistics (and in the posterior probability weighting of CIGALE, where each model receives a weight $w \propto \exp(- \chi^2/2)$), the relative odds between two solutions depend strictly on the absolute difference  $\Delta\chi^2$, not on the fractional change $\Delta\chi^2/\chi^2$. For example, a difference of $\Delta\chi^2 = 25$ corresponds to an odds ratio of $\exp(25/2) \approx 2.7\times 10^5$ (a $5\sigma$ preference for one additional degree of freedom), irrespective of the value of $\chi^2$. However, we also quote fractional reductions throughout the text alongside $\Delta\chi^2$, to provide an intuitive gauge of the relative improvement across objects and line complexes.}

\subsection{Effect of the instrumental term}
\label{sec:effect}

As summarised in Table~\ref{tab:models}, the LSF-broadened pseudo-filters introduced in Sect.~\ref{sec:lsf} improve the fit of every object in the sample compared to the standard trapezoids at identical parameter count (row b vs c, $\Delta k=0$), yielding a median $\chi^2$ and BIC reduction of $\Delta\chi^2=\Delta\mathrm{BIC} = -60.1$ ($9.4\%$, range $-24$ to $-212$; median $\Delta\chi^2_\nu=-0.15$, range $-0.52$ to $-0.06$) in the broad-line AGNs, and $\Delta\chi^2=\Delta\mathrm{BIC} = -5.8$ ($2.7\%$; median $\Delta\chi^2_\nu=-0.02$, range $-0.03$ to $0.00$) in the quiescent galaxies. %; across all 16 objects the median reduction is $\Delta\chi^2=-27.3$ ($5.3\%$).

\begin{figure*}
\centering
\includegraphics[width=\textwidth]{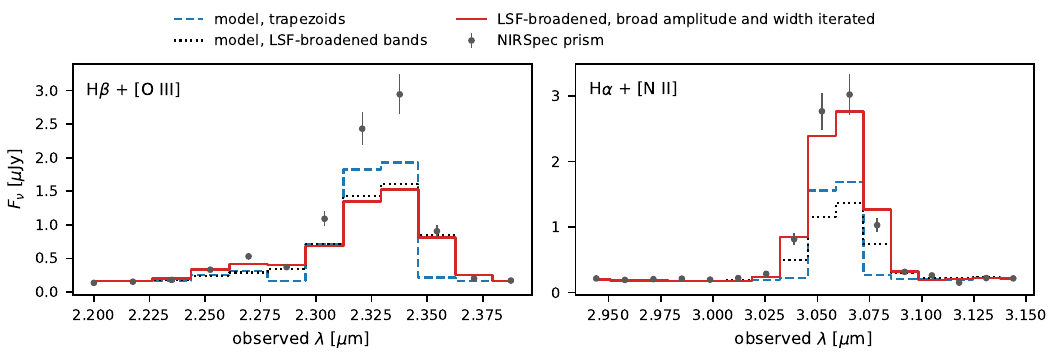}
\caption{Prism spectrum of J26~44683 ($z=3.66$) around H$\beta+$[O\,\textsc{iii}] (left) and H$\alpha+$[N\,\textsc{ii}] (right), with the best-fit models obtained through the original trapezoids (blue, dashed) and through the LSF-broadened pseudo-filters (black, dotted), each free to choose its own parameters. Through the trapezoids each line falls in too few pixels: the H$\alpha$ wings are missed. In these windows the broadened bands lower $\chi^2$ from 128 to 77 ($-40\%$) and from 153 to 93 ($-39\%$). Solid red: the LSF-broadened fit after iterating amplitude and width of the broad lines and the narrow-line ratios (Sect.~\ref{sec:balmer}; $s=7.8$, ${\rm FWHM}_{\rm BLR}=1000\,{\rm km\,s^{-1}}$; $\chi^2$ of 65 and 21 in the two windows). The model [O\,\textsc{iii}] peak remains below the data in all three fits (see text for discussion).}
\label{fig:spec}
\end{figure*}

This improvement is concentrated in the emission lines: in the ten BLAGNs, the median $\Delta\chi^2$ reductions in the H$\alpha+$[N\,\textsc{ii}] ($640\!-\!671$\,nm) and H$\beta+$[O\,\textsc{iii}] ($475\!-\!512$\,nm) complexes are $-20.2$ and $-21.1$ respectively, accounting for a median of 84\%  of the spectral $\chi^2$ gain. Figure~\ref{fig:spec} illustrates this on J26~44683: with the original trapezoids, each emission line falls in too few pixels underestimating the broad wings, whereas the broadened bands recover the width and the wings of the lines. The scaling to match the peaks requires the iteration described in Sect.~\ref{sec:balmer}.

We also checked that the lowest summed $\chi^2$ is indeed obtained with $K=1$, rather than with the sharper \texttt{msafit} point-source profile or with $K<1$. The reduced spectra thus favour the tabulated curve, although \texttt{msafit} indicates a sharper instrument.

%the scale factor $K$. Refitting the broad-line AGNs at fixed parameters (on an earlier set of fits, with the built-in narrow list and the mid-infrared anchor) gives the lowest summed $\chi^2$ for $K=1$: the sharper \texttt{msafit} point-source profile costs $\Delta\chi^2=+43$, and the broader profiles with $K=0.85$ and $0.70$ cost $+330$ and $+1033$. The reduced spectra thus favour the tabulated curve, although \texttt{msafit} indicates a sharper instrument.

\subsection{Rescaling of Balmer lines}
\label{sec:balmer}

In the initial fits ($s=1$, ${\rm FWHM}_{\rm BLR}=5000\,{\rm km\,s^{-1}}$) the model broad lines underpredict the observed Balmer peak fluxes by factors of $1.3\!-\!3.0$ ($3.0\!-\!8.8\sigma$; median $2.25$) in seven of the ten broad-line AGNs (while among the quiescents only the X-ray source M25~45474 shows a deficit). For each object, we took its initial best-fit model, decomposed the predicted spectrum into four additive component templates (total continuum, stellar nebular emission, AGN Balmer lines, and all remaining AGN lines), and performed a linear non-negative least-squares fit of those four scale factors against the observed spectrum on a dedicated test dataset: only the AGN Balmer lines required boosting, whereas the other lines needed $0.1\!-\!0.6$ of the model and the continuum $0.9\!-\!1.0$.  % Among the quiescents, only the X-ray source M25~45474 shows a deficit (see below).
%Tripling the covering factor ($C=0.3$) brings the Balmer amplitude closer to unity in six of the nine AGNs where it is measured, but raises the median $\chi^2$ of the ten AGNs by 10.4, because the other lines, which are already too strong, are further enhanced. Anchoring the lines to the mid-infrared luminosity of the AGN instead (\texttt{hb\_anchor}$\,=1$) changes $\chi^2$ by less than 5 in 14 of the 16 objects and leaves the Balmer amplitude within 0.1 in six of the nine AGNs.
%Thus, the deficit cannot be cured by an overall rescaling of the AGN line normalisation (Sect.~\ref{sec:norm}). 
We tested whether increasing the overall AGN emission-line luminosity could supply the missing Balmer flux without invoking an ad-hoc line-rescaling factor. Tripling the BLR covering factor from the reference value $C=0.1$ to $C=0.3$ increases the intrinsic line emission, bringing the required broad Balmer rescaling factor closer to unity in six of the nine AGNs with an exposed BLR. However, it degrades the overall fit, raising the median $\chi^2$ of the ten AGNs by 10.4, because the other AGN emission lines (which are already sufficiently strong or overestimated) are further boosted alongside the Balmer series. Anchoring the lines to the mid-infrared luminosity of the AGN torus rather than the UV disk also has little effect, leaving both the $\chi^2$ values and required Balmer correction factor virtually unchanged. The deficit is thus specific to the Balmer transitions and requires an independent adjustment. 

\begin{figure}
\centering
\includegraphics[width=\columnwidth]{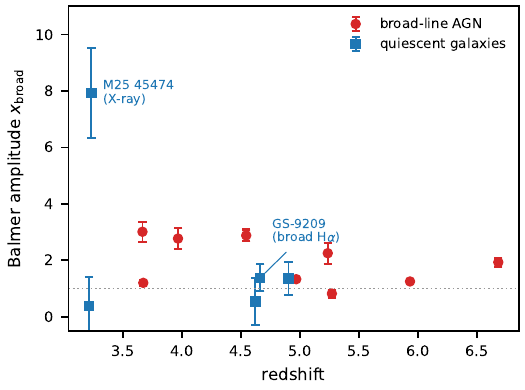}
\caption{Amplitude $x$ of the broad Balmer lines (Eq.~\ref{eq:x}) measured on the best fit of every object at fixed width and narrow $(\log U, Z)$ grid point, against redshift. Red circles: broad-line AGN. Blue squares: quiescent galaxies. The dotted line marks $x=1$. The quiescent with $x\gg1$ is the X-ray source M25~45474; GS-9209, which has a broad H$\alpha$ line \citep{Carnall2023}, has $x=1.4\pm0.5$. Not shown: M25~117643 ($\sigma_x=24$) and J26~2285 ($x=23\pm7$), whose amplitudes are unconstrained.} 
\label{fig:balmer}
\end{figure}

\emph{Closed-form amplitude and iterated refitting.}
The Balmer deficit identified via the closed-form amplitude of Eq.~\ref{eq:x} is shown as a function of redshift in Fig.~\ref{fig:balmer}: it is significant, $x=1.25\!-\!3.01$ (median 2.25, $3.0\!-\!8.8\sigma$) for the seven AGNs and $x=7.9\pm1.6$ in the X-ray quiescent M25~45474. Iterating the broad amplitude alone ($s$ free at fixed $5000\,{\rm km\,s^{-1}}$, $\Delta k=1$) converges in one to three steps to $s=1.25\!-\!4.89$ in the seven AGNs, yielding a median reduction of $\Delta\chi^2 = -40.7$ ($6.4\%$; Table~\ref{tab:models}, row d; $\Delta\mathrm{BIC}=-15.2$ over all ten AGNs).
Iterating the amplitude and width ($1000\!-\!7500\,{\rm km\,s^{-1}}$) of the broad lines together with the narrow-line $(\log U, Z)$ grid point yields the reference fits (Table~\ref{tab:models}, row e), with a median reduction of $\Delta\chi^2 = -101.1$ ($\Delta\mathrm{BIC}=-77.1$ for $\Delta k=4$; $14.9\%$ in relative terms, range $-19$ to $-236$; median $\Delta\chi^2_\nu = -0.25$). The resulting line widths (Table~\ref{tab:sample}) are close to independent medium-resolution (NIRSpec/G395M) measurements in three of the five T25 objects, see Sect.~\ref{sec:literature}.

\emph{Narrow Balmer rescaling.}
Allowing the narrow Balmer amplitude $s_{\rm nlr}$ to scale freely alongside the broad lines (Appendix~\ref{app:diagnostics}; width and narrow $(\log U, Z)$ grid point fixed) rescales nine AGNs and converges in one to three iterations, lowering their $\chi^2$ by a median $\Delta\chi^2=-73.4$ (Table~\ref{tab:models}, row f). However, at prism resolution the unresolved narrow line core and the broad line peak fall in the same pseudo-filters. As a result, the two amplitudes become degenerate: the fit gives an unphysically large factor ($2.0\!-\!42$, median 6.2) to the narrow lines, while the broad factor stays at its starting value or below in six objects (Sect.~\ref{sec:open}). This contradicts medium-resolution decompositions and distorts narrow line ratios to H\,\textsc{ii}-like values (see Sect.~\ref{sec:literature} and Appendix~\ref{app:diagnostics}). We therefore keep narrow Balmer rescaling off by default.

\subsection{Comparison with AGN-line-free fits}
\label{sec:lines_off}

We then refitted the full sample switching off the AGN emission lines (also checking that this exactly reproduces the AGN continuum of public CIGALE), through the same LSF-broadened pseudo-filters and with everything else unchanged (Table~\ref{tab:models}, row a). With respect to these runs, the lines at the starting amplitude and width lower $\chi^2$ by a median $\Delta\chi^2=-77.0$ in nine of the ten BLAGNs ($\Delta\mathrm{BIC}=-71.1$ for $\Delta k=1$, 11.7\%, row c), and the reference fits by a median $\Delta\chi^2 = -187.1$ ($\Delta\mathrm{BIC}=-157.3$ for $\Delta k=5$; 25.6\%, range $-58$ to $-419$), in all ten (row e vs a).

\begin{figure*}
\centering
\includegraphics[width=\textwidth]{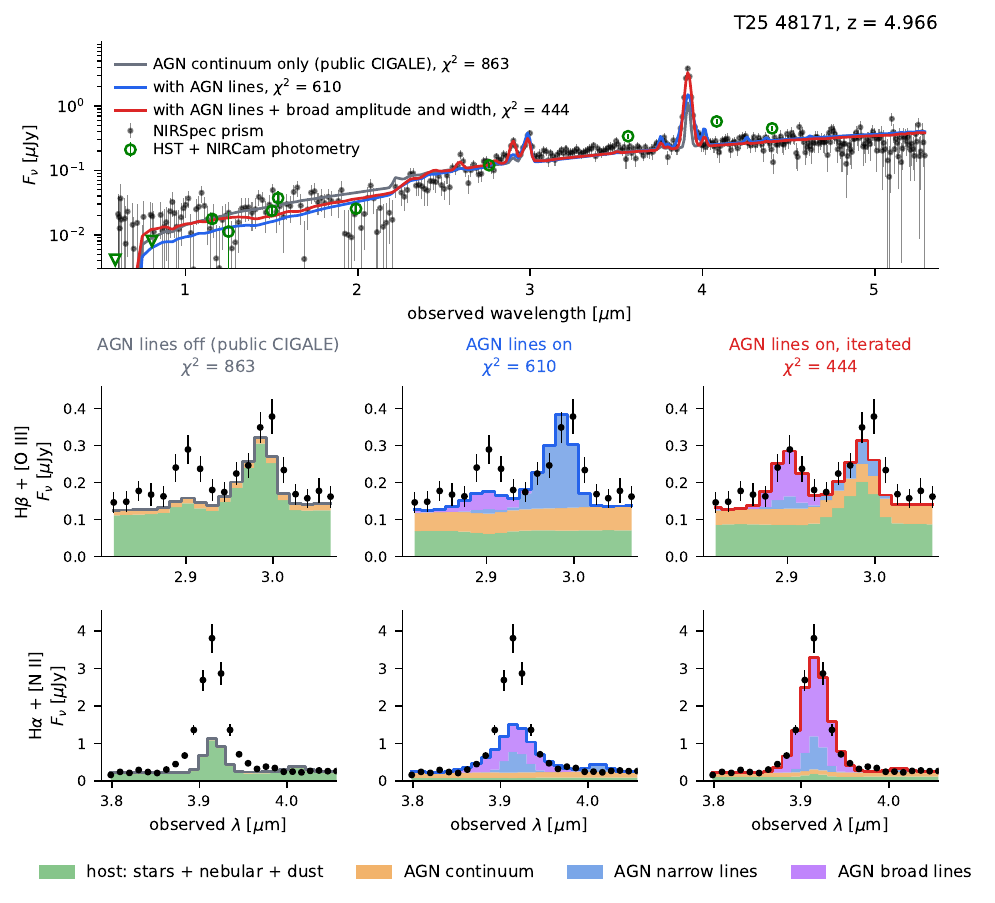}
\caption{T25~48171 ($z=4.97$) fitted three ways through the same LSF-broadened pseudo-filters: without AGN lines, as in public CIGALE-spec; with AGN lines; and with AGN lines, with amplitude and width of the broad lines and the narrow-line ratios iterated (Sects.~\ref{sec:balmer_scale} and~\ref{sec:balmer}). Top: whole prism range with the three best fits and the HST and NIRCam broad-band photometry (green open circles: detections; green open downward triangles: $1\sigma$ upper limits; F410M and F444W lie above the continuum because they include H$\alpha$). Bottom, one column per fit: H$\beta+$[O\,\textsc{iii}] and H$\alpha+$[N\,\textsc{ii}], with the model split into host (stars, nebular emission, dust), AGN continuum, and narrow and broad AGN lines, each integrated through the pseudo-filters so that they add up to the total (solid line). Black points: prism spectrum with the errors used in the fit (observed plus 10\% of the flux, in quadrature). $\chi^2$ refers to the whole fit, photometry included.}
\label{fig:public}
\end{figure*}

Figure~\ref{fig:public} shows this evolution for T25~48171. Without AGN lines (retaining only stellar nebular emission), the full H$\alpha$ flux must be assigned to a young starburst ($\mathrm{SFR}=64\,{\rm M}_\odot\,{\rm yr}^{-1}$, age 21\,Myr; $\chi^2=863$). With unscaled AGN lines the fit becomes AGN-dominated ($\chi^2=610$), and the reference fit ($\chi^2=444$, a total $49\%$ reduction) reproduces the H$\alpha$ profile to within $13\%$ at the peak pixel, about one standard deviation with the model error, with a much older host ($570$\,Myr, $M_\star=2.8\times10^9\,{\rm M}_\odot$) that supplies $64\%$ of [O\,\textsc{iii}]. 
We note that this object is known to be a so-called Little Red Dot \citep[RUBIES-EGS-42232;][]{Kocevski2025,Taylor2025}, characterised by the typical broad V-shaped continuum: a flat, faint rest-frame UV slope blueward of $2\,\mu\mathrm{m}$ and a steep, dust-reddened optical rise redward of $2.5\,\mu\mathrm{m}$ (top panel of Fig.~\ref{fig:public}). The transition between these two regimes occurs around the Balmer limit ($\lambda_{\rm rest}\simeq 3646\,\text{\AA}$, $\lambda_{\rm obs}\simeq 2.0\!-\!2.2\,\mu\mathrm{m}$), where both the prism spectrum and the NIRCam F200W band ($0.025\,\mu$Jy) lie slightly below the model continuum ($\simeq 0.036\,\mu$Jy). In our two-component fit, the smooth reddened power-law continuum of the AGN disk and the host nebular Balmer continuum partially fill in the stellar Balmer break, resulting in a slightly shallower break than observed.

The quiescent galaxies behave differently. With the lines, all six are best fitted with a type-1 AGN component, providing at most $3\%$ of the continuum. Compared with the unscaled lines (row c), the AGN-line-free fits have a lower $\chi^2$ in four of the six (median $\Delta\chi^2=-20.1$, $8\%$ of the AGN-line-free value; range $-131$ to $+32$), driven mostly by M25~36729 ($-131$) and 46683 ($-60$); against the reference fits, the median difference is only $+0.5$. This is an interesting result: without AGN lines, the model can spuriously use the AGN continuum as a smooth component that absorbs mismatches of the stellar continuum, artificially lowering the $\chi^2$ of the fit. This is indeed most evident in M25~36729 (GS-9209), where the AGN-line-free continuum supplies $35\!-\!39\%$ of the rest-frame 350--800\,nm continuum, halving the stellar mass ($2.4$ against $4.9\times10^{10}\,{\rm M}_\odot$; published literature values lie in between, Sect.~\ref{sec:literature}). However, GS-9209 does host an AGN \citep{Carnall2023}, and including its lines in the fit it supplies only $2\%$ of the total continuum. Assuming that an accretion disk bright enough to shape the optical continuum would ionise gas, optical lines should be strong; having them modelled in the fit acts as a physical prior avoiding the degeneracy.

\subsection{Comparison with published values}
\label{sec:literature}

\begin{figure*}
\centering
\includegraphics[width=\textwidth]{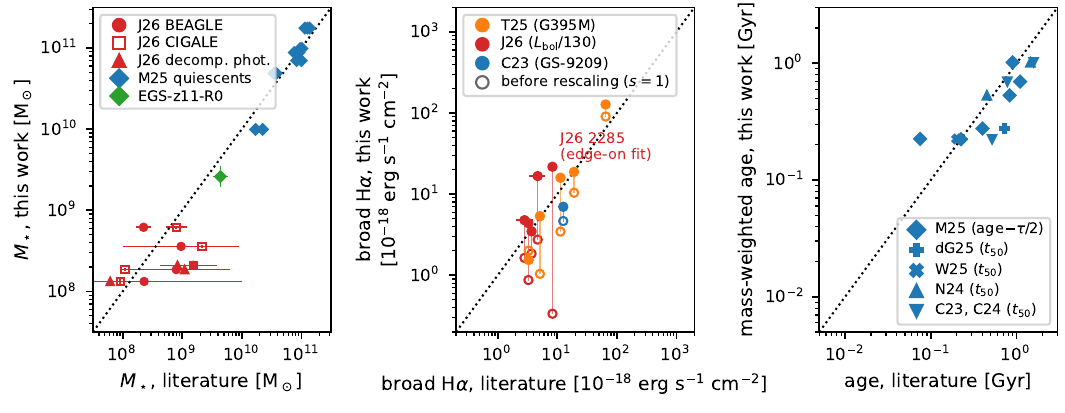}
\caption{This work against published values. Left: Bayesian stellar mass (Chabrier IMF): J26 targets against the BEAGLE (filled circles), CIGALE (open squares) and decomposed-photometry (triangles) masses of \citet{Juodzbalis2026}; M25 quiescents against \citet{Merlin2025} and the spectroscopic studies of \citet{Nanayakkara2024}, \citet{Carnall2023,Carnall2024}, \citet{deGraaff2025} and \citet{Weibel2025}; EGS-z11-R0 against \citet{Rodighiero2026}. Middle: observed broad H$\alpha$ flux of the best model against \citet{Taylor2025}, against the value implied by $L_{\rm bol}$ in \citet{Juodzbalis2026}, and against the medium-resolution value of \citet{Carnall2023} for GS-9209; open symbols: the fits with ${\tt balmer\_scale}=1$. Right: mass-weighted stellar age of the best models of the quiescents against the top-hat SFH of \citet[][age minus half the burst duration]{Merlin2025}, the $t_{50}$ of \citet{deGraaff2025} and \citet{Weibel2025}, and the formation times of \citet{Nanayakkara2024} and \citet{Carnall2023,Carnall2024}. Dotted lines: one to one.}
\label{fig:literature}
\end{figure*}

Figure~\ref{fig:literature} compares the physical properties derived from our reference fits (amplitude and width of the broad lines and narrow $(\log U, Z)$ grid point iterated, Sect.~\ref{sec:balmer}) with published values, all converted to a \citet{Chabrier2003} IMF. The general agreement is good; we stress that with about 400 spectral pseudo-bands, the statistical errors are only a few per cent, often reaching the 5\% floor that CIGALE imposes on extensive-property uncertainties (in standard CIGALE as well as this extension), and do not include systematic uncertainties from the model choices.

\emph{Quiescent galaxies.} The Bayesian stellar masses (left panel of Fig.~\ref{fig:literature}) agree with the ones of \citet{Merlin2025}, obtained with the code \texttt{z-phot} \citep{Fontana2000} on photometry only, within 0.19\,dex in five sources; they are 0.35\,dex lower in M25~117643. The differences from the spectroscopic studies \citep{Nanayakkara2024,Carnall2023,Carnall2024,deGraaff2025,Weibel2025} range from $-0.23$ to $+0.15$\,dex. All six are fitted with $\mathrm{SFR}_{10}=\mathrm{SFR}_{100}=0$; other studies sometimes find small values (up to $4\,{\rm M}_\odot\,{\rm yr}^{-1}$ in M25~79522 and below $1\,{\rm M}_\odot\,{\rm yr}^{-1}$ in M25~46683 and 117643). The mass-weighted ages (right panel of Fig.~\ref{fig:literature}) agree with the published half-mass ages for three objects, and are younger by factors of $1.4\!-\!2.6$ for the other three (M25~46683 a.k.a. ZF-UDS-7329, 36729 and 79522; the age of the last depends strongly on the assumed metallicity, \citealt{deGraaff2025}). In GS-9209 the broad H$\alpha$ of our model is 0.55 of the value measured by \citet{Carnall2023} at medium resolution, while its prism amplitude is not significant ($x=1.4\pm0.5$).

\emph{Broad-line AGNs: host masses.} The published masses of the J26 objects differ by up to 0.9\,dex between the BEAGLE and CIGALE fits of \citet{Juodzbalis2026}, and by up to 1.0\,dex between those and the masses from decomposed photometry (their masses are converted from a  \citealt{Salpeter1955} IMF, the CIGALE default, as stated in their Table 4). In our fits the masses fall within their range for three objects and 0.4--0.6\,dex below it for J26~28818 and 44683.

\emph{Broad-line AGNs: broad H$\alpha$.} \citet{Taylor2025} measured broad H$\alpha$ on G395M spectra scaled to the photometry; for J26 we derive it from the published $L_{\rm bol}=130\,L({\rm H}\alpha)$ and narrow-line $A_V$ (middle panel of Fig.~\ref{fig:literature}). Before the iteration our models give $0.20\!-\!1.40$ (median 0.54) of the published values in the nine type-1 objects, a deficit of $\sim2$ that is independent of our measurement of $x$; after it, $0.47\!-\!3.6$ (median 1.3). The largest ratios belong to J26~44683 (3.6), whose broad width reached the lower limit of $1000\,{\rm km\,s^{-1}}$, and to T25~16713 (2.0), where prism and grating disagree: over H$\alpha+$[N\,\textsc{ii}] the prism has the T25 flux for three objects, but 1.5 and 2.2 times as much for T25~33303 and 16713. The iterated widths are close to the G395M values of \citet{Taylor2025} for T25~33303 (2500 against $2055\,{\rm km\,s^{-1}}$), 48171 (2750 against 2375) and 101643 ($\le1000$ against 1100), larger for 16713 (7500 against 3340) and unconstrained for 16851 (5000, $1\sigma$ range $3074\!-\!6292$, against 1220). At the lower limit of $1000\,{\rm  km\,s^{-1}}$, reached by J26~2285, 18276, 44683 and T25~101643, a broad line can no longer be distinguished from a narrow one at prism resolution, and the broad component takes up flux that may belong to the narrow lines.

In J26~2285, fitted edge-on (Type~2), the torus obscures almost all the broad-line region ($f_{\rm BLR}=0.05$). To match the observed line profile, the iteration requires a large nominal rescaling factor of $s_{\rm broad}\simeq 64$ (yielding an effective product $s_{\rm broad} f_{\rm BLR}\simeq 3.2$); coupled with the narrowest width allowed by our grid (${\rm FWHM}_{\rm BLR}=1000\,{\rm km\,s^{-1}}$), the broad component blends into the unresolved core and absorbs part of the narrow emission, resulting in a broad H$\alpha$ flux 2.6 times that inferred from the bolometric luminosity of  \citet{Juodzbalis2026}. At $z=3.24$, the observations terminate at $\lambda_{\rm rest}\lesssim 1.25\,\mu\mathrm{m}$ and lack rest-frame mid-infrared photometry to constrain the torus dust emission directly; because the optical/UV continuum is blue and stellar-dominated, the fit disfavours exposed Type~1 accretion-disk templates (by $\Delta\chi^2=+15$ even prior to iteration) and locks onto this edge-on geometry.

\subsection{An extreme example: EGS-z11-R0}
\label{sec:z11}

We also briefly discuss the case of EGS-z11-R0, the ``red monster'' dusty galaxy at $z=11.44$ presented in \citet{Rodighiero2026}. The main fits in that work used the AGN prescriptions of public CIGALE without lines, and gave $\log M_\star=9.64\pm0.13$ with $f_{\rm AGN}\simeq0$. A preliminary version of our new model with lines was then used to better constrain possible AGN solutions, with the same prism spectrum, UNICORN NIRCam photometry (Finkelstein et al., in prep.) and MIRI photometry from F560W to F2550W (Catone et al., in prep.), upper limits included, basically confirming the standard solution; further exploring fixed $f_{\rm AGN}=0.5$ and 0.99 cost $\Delta\chi^2=3.5$ and 9.8, and at $f_{\rm AGN}=0.99$ type-2 views are excluded. 
Here we present another run which differs in the line normalisation and narrow-line ratios (Eq.~\ref{eq:anchor} and the narrow-line grid instead of the host mid-infrared anchor and the built-in list), and in the narrow-line extinction ((iii) instead of (i) in Sect.~\ref{sec:ext}). At this redshift H$\beta$ and the redder lines are beyond the prism range and the remaining ones are weak, so these choices actually are not crucial: the new fit is still stellar-dominated with a minor AGN ($f_{\rm AGN}=0.09\pm0.09$, against $0.12\pm0.13$ in the preliminary run; \citealt[][Table~A.1]{Rodighiero2026}), $\chi^2=179.9$ ($\chi^2_\nu=0.48$), $\log(M_\star/{\rm M}_\odot)=9.42\pm0.13$ (against $9.39\pm0.12$), $E(B-V)_{\rm lines}=0.40\pm0.16$\,mag, $E(B-V)_{\rm stars}=0.13$\,mag in the best model, and an unconstrained polar dust ($E(B-V)_{\rm AGN}=0.2\pm0.5$\,mag). Fitting at the instrument resolution changes $\chi^2$ by $+1.5$, and the broad Balmer amplitude is unconstrained ($x=3.8\pm7.1$). The stellar mass is sensitive only to the treatment of the noisiest bands: removing the spectral S/N cut (Appendix~\ref{app:verif}) adds 93 bands (81 negative), leaves $f_{\rm AGN}$ unchanged (Bayesian 0.09) and lowers the Bayesian stellar mass by $\sim30\%$ (from $2.61\pm0.77$ to $1.78\pm0.58\times10^9\,{\rm M}_\odot$, about $1\sigma$).

\subsection{Application to a larger broad-line AGN sample}
\label{sec:napolitano}

To verify the stability of the pipeline beyond the 16-object validation set, we applied the exact same reference setup (LSF-broadened pseudo-filters, prescription~iii, $C=0.1$, and level-2 iteration of broad amplitude, broad width, and narrow-line $(\log U, Z)$ grid point) to an independent compilation of 85 broad-line AGNs at $z=4.05\!-\!8.85$ identified across the five CANDELS fields from public NIRSpec prism surveys \citep[][78 sources with ASTRODEEP HST+NIRCam photometry and seven spectrum-only targets]{Napolitano2026}. Across this larger sample, 82 of the 85 targets are successfully fitted and iterated (75/78 with photometry and 7/7 without; the remaining three exceed the numerical $\chi^2$ threshold), with 77/82 converging within three iterations and 76/82 classified as type-1 views. The fit quality closely mirrors that of our validation sample, achieving a median $\chi^2_\nu=1.10$ (16th--84th percentile $0.72\!-\!1.65$) and a median level-2 improvement of $\Delta\chi^2=-99.3$ (16th--84th percentile $-243$ to $-30.8$), virtually identical to the $-101.1$ measured on our ten validation AGNs. Compared against the independent emission-line fits of \citet{Napolitano2026}, the recovered broad line widths yield a median ratio ${\rm FWHM}_{\rm CIGALE}/{\rm FWHM}_{\rm lit}=0.85$ (16th--84th percentile $0.57\!-\!1.18$), agreeing within a factor of $1.5$ for $56/82$ ($68\%$) and within a factor of $2$ for $66/82$ ($80\%$) of the fitted objects. Across the 82 fitted targets, the locally refined conditional $1\sigma$ ($\Delta\chi^2=1$) profile-likelihood uncertainties on ${\rm FWHM}_{\rm BLR}$ have a median half-width of $224\,{\rm km\,s^{-1}}$ (16th--84th percentile $142\!-\!433\,{\rm km\,s^{-1}}$; asymmetric medians $-219/+232\,{\rm km\,s^{-1}}$), with nine sources touching the $[1000, 8000]\,{\rm km\,s^{-1}}$ grid boundaries. A detailed analysis of the host-galaxy and black-hole properties of this broad-line AGN sample will be presented in a forthcoming companion study.

\section{Computational efficiency and scaling}
\label{sec:cost}

A key motivation for our two-stage design (Sect.~\ref{sec:balmer_scale}) is to keep the CIGALE parameter grid compact while still exploring a dense space of broad- and narrow-line properties. Across the five orientation sub-grids described in Sect.~\ref{sec:overview_results}, our baseline setup comprises $3.88\times 10^6$ models per redshift ($9.24\times 10^4$ in each of the two extreme type-2 sub-grids, $3.70\times 10^5$ in the intermediate type-2 sub-grid, $1.11\times 10^6$ for type-1 $oa=40^\circ$, and $2.22\times 10^6$ for type-1 $oa=10^\circ$). The sub-grid sizes depend on $oa$ because type-2 orientations ($i>90^\circ-oa$) have zero polar-dust attenuation on the disk and broad lines and therefore omit the $4\,E(B-V)_{\rm AGN}\times 3\,f_{\rm NLR,ext}=12$ attenuation-grid combinations explored in type-1 sub-grids; in addition, $oa=10^\circ$ contains two type-1 viewing angles ($i=30^\circ,60^\circ$) versus one ($i=30^\circ$) for $oa=40^\circ$. All timing benchmarks below were measured on a single-socket 96-core (192-thread) AMD EPYC~9654P server (up to $3.7\,{\rm GHz}$) with $755\,{\rm GiB}$ of RAM, running CIGALE with 96 parallel workers (\texttt{cores = 96}; note that while model generation scales across CPU cores, the Bayesian PDF evaluation step in CIGALE is memory-bandwidth limited and benefits little from very large core counts). In the initial multi-redshift batches (five to six redshifts per subsample, 16 distinct redshifts total), computing the model grids accounts for $>95\%$ of the $\sim 3.4\,$h wall-clock runtime ($\sim 12.8\,$min per redshift for all five sub-grids combined, during which rest-frame SED construction is amortised across redshifts), whereas the Bayesian fitting step takes only $\sim 23\,$s across all batches ($\lesssim 1.5\,$s per object).
    
In the post-fit iteration, for each object the best-fit broad Balmer amplitude $x$ is first solved in closed form (Eq.~\ref{eq:x}) across all 345 $(\log U, Z)$ grid points ($15\,\log U \times 23\,Z$) and 29 broad-line widths ($1000\!-\!8000\,{\rm km\,s^{-1}}$) (spanning roughly $10^4$ line combinations in a few seconds) before launching 1--3 targeted refits on the baseline grid for the 12 objects that pass the significance threshold (the ten AGNs, GS-9209 and M25~45474). On the same 96-core server, this iterative phase takes $\sim 13.8\,$h across the 20 single-object iterations required ($\sim 41\,$min per iteration, or $\sim 1.15\,$h per iterated object), bringing the total runtime for the 16-object reference sample to $\sim 17.2\,$h. The iterative phase dominates the total wall-clock time because each iteration launches an isolated single-redshift run across all five orientation sub-grids without multi-redshift amortisation of rest-frame SED construction (again $>95\%$ in model computation and $<1\,$s in fitting; an optimisation restricting each refit to compatible sub-grids is discussed below).

By contrast, expanding the CIGALE grid directly scales geometrically with the number of added dimensions, $O(N_z \prod_k n_k)$. Even adding a coarse sampling of the same four degrees of freedom handled post-fit, for example five values each of $\log U$, $Z$ and $s$, and six values of ${\rm FWHM}_{\rm BLR}$ (750 combinations in total, still over an order of magnitude sparser than our post-fit scan), alongside the same host and torus grid would multiply the model count by a factor of 750, to $\sim 2.9\times 10^9$ models per redshift. At our measured throughput, computing such a grid for 16 distinct redshifts would require $\sim 2500\,$h ($\sim 100\,$days) on the same 96-core AMD EPYC server; while CIGALE's \texttt{blocks} parameter keeps peak RAM usage manageable by processing the grid in chunks, the total computation time remains prohibitive. Multi-parameter in-grid modules such as \texttt{Nebular\_AGN} \citep{Zhang2026}, which add ionisation parameter, density, metallicity, X-ray slope and covering factors directly to the CIGALE grid, therefore face a steep trade-off: to remain computationally viable on hundreds of spectroscopic channels, they must reduce the star-formation history, stellar population and dust-attenuation grids of the host galaxy. Our approach preserves the full resolution of both the host and AGN continuum grids without sacrificing spectral-line flexibility.

The scaling regimes of the two strategies are complementary. An expanded grid pays a high fixed cost per distinct redshift ($N_z$) that amortises if many objects share identical redshifts, whereas our post-fit iteration incurs a cost that grows linearly with the number of iterated targets, $O(N_{\rm obj})$. For typical JWST spectroscopic follow-up samples of tens of targets (where almost every source has its own redshift), the two-stage method is faster by two to three orders of magnitude. For future survey-scale samples ($N_{\rm obj} \gtrsim 10^3$), the linear per-object refit time ($\sim 1.15\,$h per object in our current loop, which re-runs all five orientation sub-grids sequentially for each target) can be cut substantially by restricting each refit to the orientation sub-grids compatible with the object's initial fit and running independent single-object refits in parallel across core subsets.

%-------------------------------------------------------------------
\section{Open points}
\label{sec:open}

Some parts of the model rest on choices that the present tests, run on a limited dataset, do not settle. We list them here, analysing in more depth the results presented in Sect.~\ref{sec:valid}.

\paragraph{Balmer ratios and extinction.} The broad Balmer ratios of the line list are averages of observed broad components. They may therefore contain part of the mean reddening of the quasars they come from, which cannot be separated from the steepening produced by radiative transfer in the broad-line region. The module applies the object-specific polar-dust reddening on top of these empirical ratios, effectively treating them as intrinsically unreddened. If the whole difference between the broad H$\alpha$/H$\beta = 3.88$ and Case~B were due to dust, it would correspond to $E(B-V)\simeq0.3$\,mag (SMC curve), and the intrinsic broad luminosities reported by the code would be overestimated by at most a factor of 1.9 for H$\alpha$ and 2.5 for H$\beta$. The fits are not affected, since the broad normalisation is set by the free factor. Moreover, this effect alone cannot account for the full deficit, which reaches factors of $4\!-\!5$ in some objects. In our sample, the required factor does not correlate with the polar extinction: the largest factor of the amplitude-only iteration (4.9, J26~44683) belongs to an object with polar dust $E(B-V)=0.3$\,mag, while objects with $E(B-V)=1\!-\!2$\,mag need $1.3\!-\!3.9$, indicating that the deficit is not simply an artefact of over-attenuation by polar dust.

\begin{figure}
\centering
\includegraphics[width=\columnwidth]{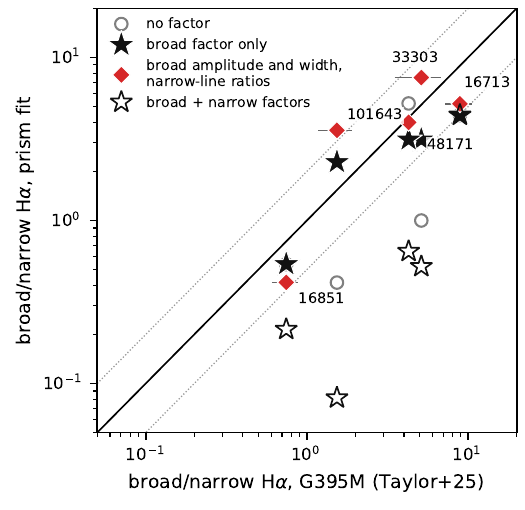}
\caption{Broad-to-narrow H$\alpha$ ratio of the five T25 broad-line AGNs: G395M decomposition of \citet{Taylor2025} (observed fluxes) against the best models of our prism fits (attenuated luminosities; narrow = host nebular + narrow AGN lines) without rescaling (grey circles), with the broad Balmer factor iterated (filled stars), with amplitude and width of the broad lines and narrow $(\log U, Z)$ grid point iterated (red diamonds, the reference fits), and with broad and narrow factors iterated (open stars), all with prescription (iii). Horizontal bars: errors of the G395M ratios. In T25~16713, which is not rescaled, the grey circle and the two stars coincide. Solid line: 1:1; dotted lines: factors of two.}
\label{fig:broadnarrow}
\end{figure}

\paragraph{Rescaling of the narrow Balmer lines.} If both Balmer amplitudes are rescaled (Sect.~\ref{sec:balmer} and Appendix~\ref{app:diagnostics}), the missing Balmer flux can be attributed to both the broad and the narrow lines. At prism resolution the narrow core and the peak of the broad profile fall in the same pseudo-filters, and the two amplitudes are anti-correlated: in six objects the two-amplitude fit gives the whole excess to the narrow lines (J26~2285, 18276, 40132, 44683, T25~101643 and 16851, whose broad factor drops to 0.55). A broad line narrower than $5000\,{\rm km\,s^{-1}}$ has the same effect (Sect.~\ref{sec:literature}). This degeneracy can be assessed using the medium-resolution G395M decompositions of the T25 objects (\citealt{Taylor2025}; Sect.~\ref{sec:literature}), as shown in Fig.~\ref{fig:broadnarrow} for the broad-to-narrow H$\alpha$ ratio. Without rescaling, the model ratio is too low in three of the five objects, by factors of $2.0\!-\!5.1$. With the broad factor alone, the prism fits recover the G395M ratio within 1.7 in four objects and within 2.0 in T25~16713 (which is not rescaled); with width and narrow $(\log U, Z)$ grid point also iterated, within 1.8 in four and 2.3 in T25~101643. In contrast, leaving the narrow factor free severely distorts the line budget, yielding broad-to-narrow ratios that disagree with the G395M values by factors of $3.5\!-\!19$ in four objects.
%For the T25 objects, \citet{Taylor2025} decomposed H$\alpha$ in medium-resolution G395M spectra  (Fig.~\ref{fig:broadnarrow}). Without rescaling, the model broad-to-narrow ratio is too low in three of the five, by factors of $2.0\!-\!5.1$, which confirms the deficit on independent data. With the broad factor alone the prism fits recover the medium-resolution ratio within 1.7 in four objects and within 2.0 in T25~16713, which is not rescaled; with width and narrow node also iterated, within 1.8 in four and 2.3 in T25~101643; with the narrow factor free instead, the ratios are wrong by factors of $3.5\!-\!19$ in four objects. 
A free narrow factor is also inconsistent with the narrow-line model, since it changes the Balmer lines but not the forbidden ones: from the starting $(\log U, Z)$ grid point, it lowers [O\,\textsc{iii}]\,$\lambda5007$/H$\beta$ from 15.2 to $0.4\!-\!7.6$ and [N\,\textsc{ii}]\,$\lambda6583$/H$\alpha$ from 0.54 to $0.01\!-\!0.27$, values of H\,\textsc{ii} regions in the diagrams of \citet{Kewley2006} and \citet[][Appendix~\ref{app:diagnostics}]{Mazzolari2024}. We therefore keep the rescaling off by default. The narrow-line grid changes all the ratios together, and the iteration with width and $(\log U, Z)$ grid point reaches a lower $\chi^2$ in nine of the ten AGNs (median $\Delta\chi^2=-11.4$, up to $-123$) without breaking them.

\paragraph{Extinction of the narrow lines.} With prescription (i) of Sect.~\ref{sec:ext}, in which the narrow lines can be reddened only when the disk is visible, five of the six quiescents prefer a type-1 AGN, by 15 to 55 in $\chi^2$, with $f_{\rm AGN}$ up to 0.5. Prescription (ii), which applies host attenuation at every orientation but excludes polar dust from the narrow lines, reduces this preference to at most 21. However, it slightly degrades the quiescent fits (median $\Delta\chi^2=+0.6$, up to $+10.6$ in M25~45474) and, for the heavily reddened AGN J26~40132 ($E(B-V)_{\rm pol}=2.0$\,mag), leaves no model within the numerical range of the likelihood ($\chi^2 > 1400$), as unattenuated narrow lines severely conflict with the reddened continuum. Prescription (iii), which applies both screens at every orientation, resolves this issue. The largest improvements are concentrated in the four AGNs with heavy polar extinction (J26~40132 by $\Delta\chi^2=-267$, T25~48171 by $-147$, T25~16713 by $-137$, and T25~33303 by $-68$), whose narrow lines require polar dust; for the remaining twelve objects in the sample, where polar dust is negligible, the fits are essentially neutral, with $\Delta\chi^2$ clustered between $-12.9$ and $+3.2$, with the exception of J26~44683 ($+10.2$; median $\Delta\chi^2=-2.1$ across the full sample). Furthermore, the spurious type-1 preference decreases in four quiescents (e.g.\ from 55 to 21 in M25~46683) and changes by less than 2 in the other two. The fraction of polar extinction applied to the narrow lines (\texttt{nlr\_ext\_frac}) is 1 in 13 of the 16 objects. With prescription~(iii) the initial broad Balmer deficit is also smaller: seven AGNs require rescale factors $x=1.25\!-\!3.0$ (median 2.25), compared to eight with $x=1.2\!-\!6.3$ (median 4.0) under prescription~(i). 

In tests using a fixed narrow-line template, part of the gain from prescription~(iii) compensated for a template defect: the fixed ratio [S\,\textsc{iii}]\,$\lambda9530$/[O\,\textsc{iii}]\,$\lambda5007=0.20$ was at least a factor of 2.4 too high compared to observations in four of the five AGNs at $z\le4.6$ (where [S\,\textsc{iii}]\,$\lambda\lambda9069,9530$ is within the prism range), leading the fit to artificially invoke host dust to suppress the excess [S\,\textsc{iii}]. With the photoionisation grid adopted in our reference fits, this ratio is no longer fixed. A post-fit amplitude test confirms that the grid reproduces [S\,\textsc{iii}] consistently: the line amplitude is $0.3\pm0.5$, $0.7\pm0.2$, $0.9\pm0.1$, and $1.3\pm1.2$ of the model in the four objects where it is covered (J26~44683, T25~16713, J26~2285, and T25~101643), all within $2\sigma$ of unity. However, matching the low [S\,\textsc{iii}] pushes the grid towards low metallicity ($Z\lesssim0.1\,Z_\odot$ in six of the ten AGNs), which also weakens the AGN narrow [O\,\textsc{iii}], so  that the host nebular emission supplies most of the observed [O\,\textsc{iii}].

\paragraph{Width of the narrow lines.} To assess the impact of the narrow-line profile on the fits, we recalculated all AGN narrow lines as Gaussians with FWHM from 300 to $2500\,{\rm km\,s^{-1}}$, keeping their total fluxes and the rest of the best-fit model fixed, and integrated them through the broadened pseudo-filters. In the fits prior to the post-fit iteration, where the broad lines are held at their default parameters ($s=1$ and ${\rm FWHM}=5000\,{\rm km\,s^{-1}}$), $\chi^2$ decreases monotonically up to $1500\!-\!2500\,{\rm km\,s^{-1}}$ in six of the ten AGNs (by up to $\Delta\chi^2=-75$ in T25~16713), regardless of the instrumental LSF model: wider narrow lines artificially supply flux in the line wings where the fixed broad lines fall short. In the reference fits however, where the amplitude and width of the broad lines are iterated, this runaway towards broad narrow lines disappears: no AGN improves by more than $\Delta\chi^2=-3.4$ at any tested width, while the largest widths degrade the fit substantially (by up to $\Delta\chi^2=+102$ in J26~2285 at $2500\,{\rm km\,s^{-1}}$). The only source that still prefers a broader profile is the X-ray detected quiescent galaxy M25~45474 (improving by $\Delta\chi^2=-12$ at $2500\,{\rm km\,s^{-1}}$), which likely absorbs an unmodelled broad component. Because the narrow lines are unresolved at the NIRSpec prism resolution ($R\sim30\!-\!300$) and their velocity dispersion is unconstrained by these spectra, we decide to keep their FWHM fixed at the fiducial value of $500\,{\rm km\,s^{-1}}$.

\paragraph{Geometry of the broad-line region.} Equation~(\ref{eq:fblr}) defines the fraction of the broad-line region seen unattenuated: $f_{\rm BLR}=0.50\!-\!0.95$ in the type-1 views of our grid, and a few per cent in the type-2 views just beyond the rim of the torus. At prism resolution, the spectra constrain only the net flux of the broad lines, which scales as the product of $f_{\rm BLR}$ and the broad amplitude: a partially obscured BLR with a larger intrinsic amplitude produces the same observable broad-line emission as a fully exposed BLR with a smaller amplitude, differing only subtly in the disk continuum and polar extinction. To test the sensitivity of our results to this prescription, we moved the transition sharply to the rim, setting $f_{\rm BLR}=1$ for every type-1 viewing angle. Before the post-fit iteration, this fully exposed geometry yields a modest improvement across the sample (median $\Delta\chi^2=-1.7$), driven predominantly by two objects (T25~48171 with $\Delta\chi^2=-41$ and J26~28818 with $\Delta\chi^2=-35$). After iterating the broad-line amplitude and width, however, this difference disappears on average (median $\Delta\chi^2\sim0$, although J26~28818 and T25~101643 change by $+46$ and $-36$), as the post-fit broad amplitude absorbs the exposed fraction ($s_{\rm broad}$ adjusts to smaller values where $f_{\rm BLR}$ is larger). The empirical scaling factor therefore fully compensates for the specific choice of geometry, and we retain Eq.~(\ref{eq:fblr}).

\paragraph{AGN diversity, Eddington regime, and line profiles.} While the single photoionisation template adopted for our BLR list represents an average sub-Eddington AGN \citep{Jin2012a,Ho2008,Ananna2022}, JWST has uncovered an abundant population of intermediate- and low-luminosity broad-line AGNs at $z>4$ \citep[e.g.][]{Harikane2023,Matthee2024,Maiolino2024,Kocevski2025} that frequently show X-ray weakness \citep[e.g.][]{Maiolino2025,Tortosa2026}, prominent narrow H$\alpha$ cores, and accretion rates near or above the Eddington limit. Harder or slim-disk ionising continua in high-Eddington systems can modify the intrinsic Balmer-to-forbidden and permitted line ratios relative to our baseline template, potentially contributing to the empirical broad Balmer deficit absorbed by $s_{\rm broad}$. Similarly, along the local Eigenvector~1 sequence \citep{Boroson1992,Sulentic2000,Marziani2018}, broad Balmer line shapes correlate with Eddington ratio and BLR kinematics: high-Eddington Population~A sources ($\mathrm{FWHM}\lesssim 4000\,{\rm km\,s^{-1}}$) tend to display Lorentzian wings linked to turbulent or radiatively driven motions, whereas Population~B sources ($\mathrm{FWHM}\gtrsim 4000\,{\rm km\,s^{-1}}$) exhibit Gaussian or double-Gaussian profiles characteristic of Keplerian dynamics \citep{Kollatschny2013}. Our choice of purely Gaussian profiles is appropriate at NIRSpec prism resolution ($R\sim 30\!-\!300$), where instrumental broadening dominates over wing-shape differences, and remains practical even on $R\sim 1000$ gratings where H$\alpha$+[N\,\textsc{ii}] blending already requires constrained narrow-line decompositions \citep[e.g.][]{Maiolino2024,Kocevski2025}. Finally, extreme Little Red Dots such as T25~48171 may involve physical regimes beyond standard host-plus-torus SED templates, such as dense ionised gas cocoons generating non-stellar Balmer breaks, steep Balmer decrements, and exponential or Lorentzian electron-scattering wings \citep[e.g.][]{deGraaff2025b,deGraaff2026,Rusakov2026,Juodzbalis2026}; however, as stated in Sect.~\ref{sec:intro}, the present extension is aimed primarily at modelling regular AGN emission and host galaxies consistently in panchromatic fits (note also that our model adds AGN emission lines without an AGN nebular continuum), rather than capturing the full physics of exotic LRD envelopes.

\paragraph{Ly$\alpha$ emission: broad-line versus host constraints.} A related open issue concerns the origin of Ly$\alpha$ emission in high-redshift broad-line AGNs and their ``Little Red Dot'' (LRD) versus ``Little Blue Dot'' (LBD) sub-populations, where observations indicate that LRDs can display strong, broad Ly$\alpha$ emission kinematically consistent with broad H$\alpha$ \citep[see e.g.][Sect.~12]{Geris2026}. In our photoionisation lists (Table~\ref{tab:lines}), the intrinsic BLR ratios are $\mathrm{Ly}\alpha/\mathrm{H}\beta=28.3$ ($\mathrm{Ly}\alpha/\mathrm{H}\alpha\simeq7.3$), compared to $\mathrm{Ly}\alpha/\mathrm{H}\beta=0.33$ ($\mathrm{Ly}\alpha/\mathrm{H}\alpha\simeq0.12$) at the starting NLR $(\log U, Z)$ grid point (median $0.09$, range $0.002\!-\!19.4$ across the 345-point grid). Because the default SMC polar-dust curve in \texttt{skirtor2016} rises steeply into the far-UV ($k(\mathrm{Ly}\alpha)=17.43$ against $k(\mathrm{H}\beta)=3.30$ and $k(\mathrm{H}\alpha)=2.30$), the visibility of BLR Ly$\alpha$ in the model depends drastically on $E(B-V)_{\rm AGN}$: for lightly reddened blue AGNs ($E(B-V)_{\rm AGN}=0.03\!-\!0.10$\,mag), the attenuated BLR retains $\mathrm{Ly}\alpha/\mathrm{H}\beta\simeq19\!-\!7.7$ ($\mathrm{Ly}\alpha/\mathrm{H}\alpha\simeq4.8\!-\!1.8$), capable of competing with or dominating host star-forming Ly$\alpha$; at $E(B-V)_{\rm AGN}=0.30$\,mag it already drops to $\mathrm{Ly}\alpha/\mathrm{H}\beta\simeq0.57$ ($\mathrm{Ly}\alpha/\mathrm{H}\alpha\simeq0.11$); and at the heavy polar extinctions fitted in reddened AGNs and LRDs ($E(B-V)_{\rm AGN}=1.0\!-\!2.0$\,mag; Table~\ref{tab:sample}), a uniform foreground polar-dust screen suppresses direct BLR Ly$\alpha$ completely ($\mathrm{Ly}\alpha/\mathrm{H}\alpha<10^{-5}$), leaving only host-galaxy nebular emission. Consequently, detecting prominent broad Ly$\alpha$ in heavily reddened LRDs \citep{Geris2026} cannot be reconciled with a uniform foreground screen acting equally on the optical and far-UV BLR, and points instead to patchy/clumpy dust geometry, scattered light, or unobscured escape channels \citep[e.g.,][]{Tang2026}. We also note two model limitations for Ly$\alpha$ interpretation: our default post-fit factor $s_{\rm broad}$ scales only the four broad Balmer lines (not Ly$\alpha$, unless \texttt{blr\_scale} is used), and CIGALE treats Ly$\alpha$ as an optically thin Gaussian attenuated by foreground dust and mean IGM absorption rather than full resonant radiative transfer.

\paragraph{Missing lines.} While the narrow-line grid includes the Paschen and Brackett series, He\,\textsc{i}\,$\lambda\lambda5876,10830$,  [Fe\,\textsc{ii}], and Mg\,\textsc{ii}, none of these transitions are currently present in the broad-line template, which is restricted to 18 UV-optical lines up to H$\alpha$. Furthermore, non-Balmer broad lines included in the template (such as C\,\textsc{iv}\,$\lambda\lambda1548,1551$, He\,\textsc{ii}\,$\lambda1640$, and N\,\textsc{v}) have fixed flux ratios relative to H$\beta$, set by the single photoionisation model, whereas the physics of the BLR remain poorly constrained at both low and high redshift \citep[e.g.][]{Korista2004,Devereux2018,Czerny2019,Kuhn2024}. In particular, the model does not include an explicit Baldwin effect \citep{Baldwin1977}, whereby the equivalent width of high-ionisation UV lines such as C\,\textsc{iv}\,$\lambda\lambda1548,1551$ anti-correlates with continuum luminosity, because CIGALE SED models are scale-invariant during grid construction and scale linearly with luminosity at fitting time (whereas any luminosity trend in the optical Balmer lines is absorbed per object by $s_{\rm broad}$). Consequently, an object exhibiting broad C\,\textsc{iv}, broad He\,\textsc{i}\,$\lambda10830$, or near-infrared broad Paschen emission significantly stronger than standard photoionisation ratios would be poorly reproduced, because our default reference iteration scales only the broad Balmer lines ($s_{\rm broad}$). To model such sources accurately, future developments will need to incorporate broad He\,\textsc{i}, Paschen, and optical/UV Fe\,\textsc{ii} emission into the BLR template, or introduce independent scaling factors for non-Balmer broad lines (a global scaling of all broad lines is already available, see Appendix~\ref{app:tech_balmer}).

%-------------------------------------------------------------------
\section{Summary}
\label{sec:summary}

We have presented a new implementation of AGN emission lines in the CIGALE-spec spectro-photometric fitting code. We have added 18 broad and 111 narrow AGN emission lines to the \texttt{skirtor2016} module: the broad-line ratios are computed from a single photoionisation model with an empirical broad Balmer decrement, weighted by a smooth viewing-angle function, and reddened by polar dust (representing the physical dust screen distributed along the AGN polar ionisation cones already included in \texttt{skirtor2016}, which attenuates the disk, BLR, and narrow lines rather than the host stellar light, and re-emits in the infrared); the narrow lines are drawn from a photoionisation grid covering a wide range of ionisation parameters and metallicities, and can be reddened by host dust, polar dust, or both. Both line sets are normalised to the Ly$\alpha$ continuum of the accretion disk via a covering factor, and their Gaussian profiles are integrated analytically to ensure exact flux conservation. We have also shown that the per-pixel pseudo-filters of original CIGALE-spec compare models and data at a resolution higher than the instrumental one. Broadening these pseudo-filters to the instrumental resolution (which is mathematically equivalent to convolving every model) eliminates a $25\%$ dependence of line fluxes on sub-pixel centroid position. This instrument-resolution matching also applies directly to the stellar nebular emission. A forward model of the NIRSpec micro-shutter assembly confirms a Gaussian line-spread profile, and the observed spectra favour the tabulated resolution curve.

On a test sample of 16 JWST targets (ten broad-line AGNs and six quiescent galaxies), we found that:

\begin{itemize}

\item Adding AGN emission lines transfers Balmer and [O\,\textsc{iii}] emission previously assigned to stellar nebular emission to the AGN component, lowering $\chi^2$ by a median $\Delta\chi^2=-77$ ($\Delta\mathrm{BIC}=-71$, 12\%) for the broad-line AGNs at baseline parameters relative to AGN-line-free fits. Broadening the pseudo-filters to the instrumental resolution lowers $\chi^2$ by a further median $\Delta\chi^2=\Delta\mathrm{BIC}=-60.1$ for the broad-line AGNs and $-5.8$ for the quiescents, primarily improving the H$\alpha$ and H$\beta$ complexes. Applying host and polar dust extinction to the narrow lines at all orientations (prescription~iii) yields large improvements in the four heavily reddened AGNs (gaining up to $\Delta\chi^2=-267$, with a median $\Delta\chi^2=-2.1$ across the full sample and for the quiescents) and reduces the spurious type-1 preference of the quiescent galaxies.

\item The main remaining residuals stem from a deficit of the broad Balmer lines, by factors of $1.3\!-\!3.0$ ($3.0\!-\!8.8\sigma$) in seven of the ten broad-line AGNs and in one X-ray detected quiescent galaxy, confirmed by medium-resolution grating measurements. A post-fit amplitude, solved in closed form and iterated, converges in one to three steps to factors of $1.3\!-\!4.9$ and lowers the $\chi^2$ of these seven AGNs by a median $\Delta\chi^2=-40.7$. Iterating simultaneously the broad amplitude, the broad-line FWHM, and the narrow-line $(\log U, Z)$ grid point lowers the $\chi^2$ of the ten broad-line AGNs by a median $\Delta\chi^2=-101.1$ ($\Delta\mathrm{BIC}=-77.1$; range $-19$ to $-236$) with broad widths close to medium-resolution grating measurements in three of the five objects where these are available. A second amplitude on the narrow Balmer lines is degenerate with the broad one at prism resolution, contradicts the medium-resolution decompositions, and is therefore disabled by default.

\item The physical origin of the broad Balmer deficit remains an open point, and likely arises from a combination of effects: limitations of a single broad-line photoionisation template, the assumed equality between intrinsic broad and narrow H$\beta$ emission (Sect.~\ref{sec:norm}), residual reddening folded into the empirical broad Balmer decrement, or object-to-object diversity in the ionising continuum. Simply rescaling the total AGN emission-line luminosity via the covering factor $C$ scales all lines together and cannot explain or cure a deficit confined to the Balmer lines without severely overpredicting the forbidden transitions.

\item Because the AGN is now modelled with its emission lines, its continuum can no longer act as an unconstrained smooth component that absorbs mismatches of the stellar continuum. Without AGN lines, four of the six quiescent galaxies appeared spuriously better fitted (median $\Delta\chi^2=-20.1$, $8\%$), which in M25~36729 (GS-9209) artificially halved the inferred stellar mass. Requiring the AGN to carry physically consistent lines breaks this continuum degeneracy and ensures robust stellar population parameters.

\end{itemize}

Applying the same reference pipeline to a larger sample of 85 broad-line AGNs at $z=4.05\!-\!8.85$ (\citealt{Napolitano2026}; Sect.~\ref{sec:napolitano}) confirms these results, fitting 82/85 targets with a median $\chi^2_\nu=1.10$, a median level-2 gain of $\Delta\chi^2=-99.3$, and broad widths within a factor of two of independent spectral measurements in $80\%$ of cases.

The complete code is available for downloading from \url{http://www.astrodeep.eu} and \url{https://cigale.lam.fr}\footnote{Direct \texttt{gitlab} link: \url{https://gitlab.lam.fr/cigale/cigale/-/tree/spec_AGN_merlin26}}.

\section*{Acknowledgments}
This work made use of CIGALE \citep{Boquien2019}, CIGALE-spec \citep{Burgarella2025} and of \texttt{msafit} \citep{deGraaff2024}. Implementation, analysis and writing were performed with the aid of LLMs.
Part of the research activities described in this paper were carried out with
contribution of the Next Generation EU funds within the National Recovery and
Resilience Plan (PNRR), Mission 4 - Education and Research, Component 2 -
From Research to Business (M4C2), Investment Line 3.1 - Strengthening and
creation of Research Infrastructures, Project IR0000034 – ``STILES -
Strengthening the Italian Leadership in ELT and SKA''.\\
MB acknowledges support by the ANID BASAL project FB210003. LN acknowledges support from the ERC synergy grant 101166930 - RECAP. This work was supported by the French government through the France 2030 investment plan managed by the National Research Agency (ANR), as part of the Initiative of Excellence of Universit\'e C\^ote d'Azur under reference No.\ ANR-15-IDEX-01. This research was funded, in whole or in part, by the French National Research Agency (ANR), grant ANR-25-CE31-0192 (project CIGALE2D).

\bibliographystyle{mn2e}
\bibliography{references_corrected}

%-------------------------------------------------------------------
\begin{appendix}

\section{Fits of the observed sample}
\label{app:fits}

\begin{figure*}
\centering
\includegraphics[width=\textwidth]{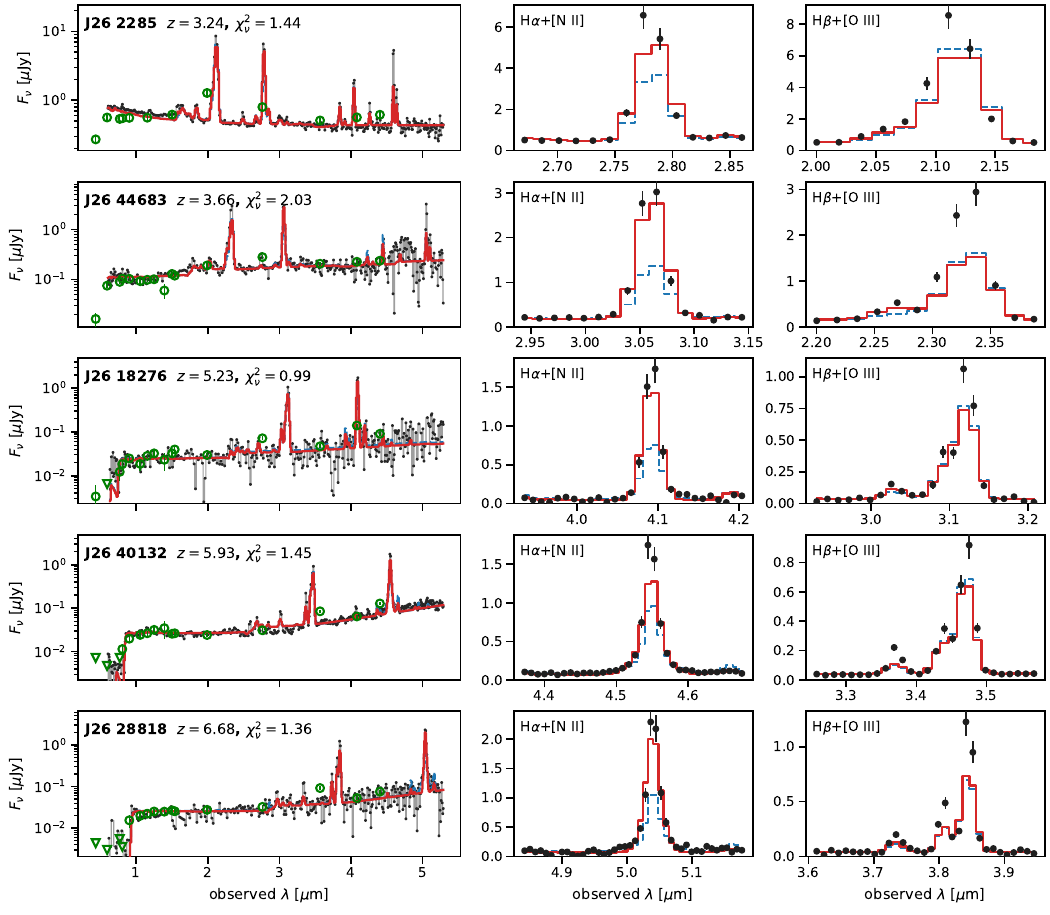}
\caption{Best-fit spectra of the five broad-line AGN from \citet[][J26]{Juodzbalis2026}, ordered by increasing redshift. Left column: full NIRSpec prism; grey line and dark points: observed spectrum (small open downward triangles: $1\sigma$ upper limits for non-positive channels); green open circles and open downward triangles: HST and NIRCam broad-band detections and $1\sigma$ upper limits; red step curve: reference best fit after iterating amplitude and width of the broad lines and the narrow $(\log U, Z)$ grid point (Sect.~\ref{sec:balmer_scale}); blue dashed step curve: fit before the iteration (\texttt{balmer\_scale}$\,=1$). Middle and right columns: linear-scale zooms around the two reddest line complexes covered by the spectrum, with $1\sigma$ error bars including the 10\% fractional error. Data and models are evaluated through the LSF-broadened pseudo-filters.}
\label{fig:app_j26}
\end{figure*}

\begin{figure*}
\centering
\includegraphics[width=\textwidth]{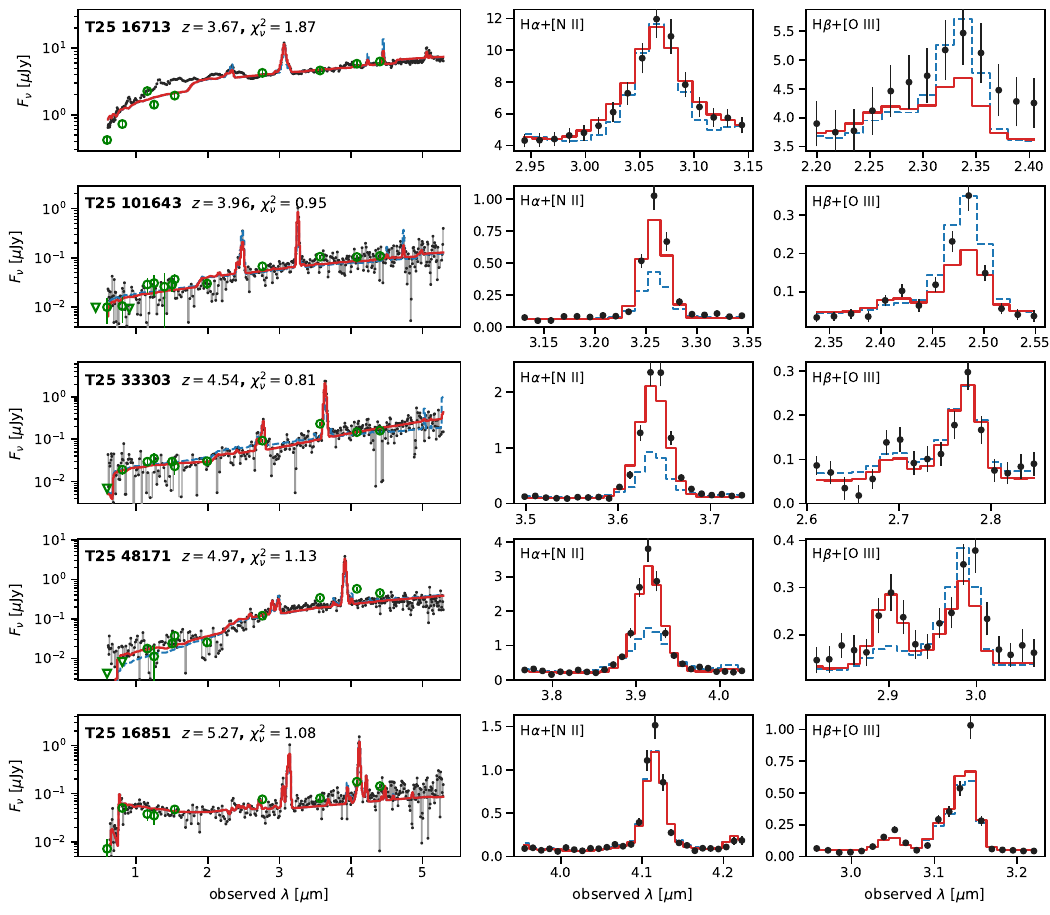}
\caption{As Fig.~\ref{fig:app_j26}, for the five broad-line AGN of \citet[][T25]{Taylor2025}.}
\label{fig:app_t25}
\end{figure*}

\begin{figure*}
\centering
\includegraphics[width=\textwidth]{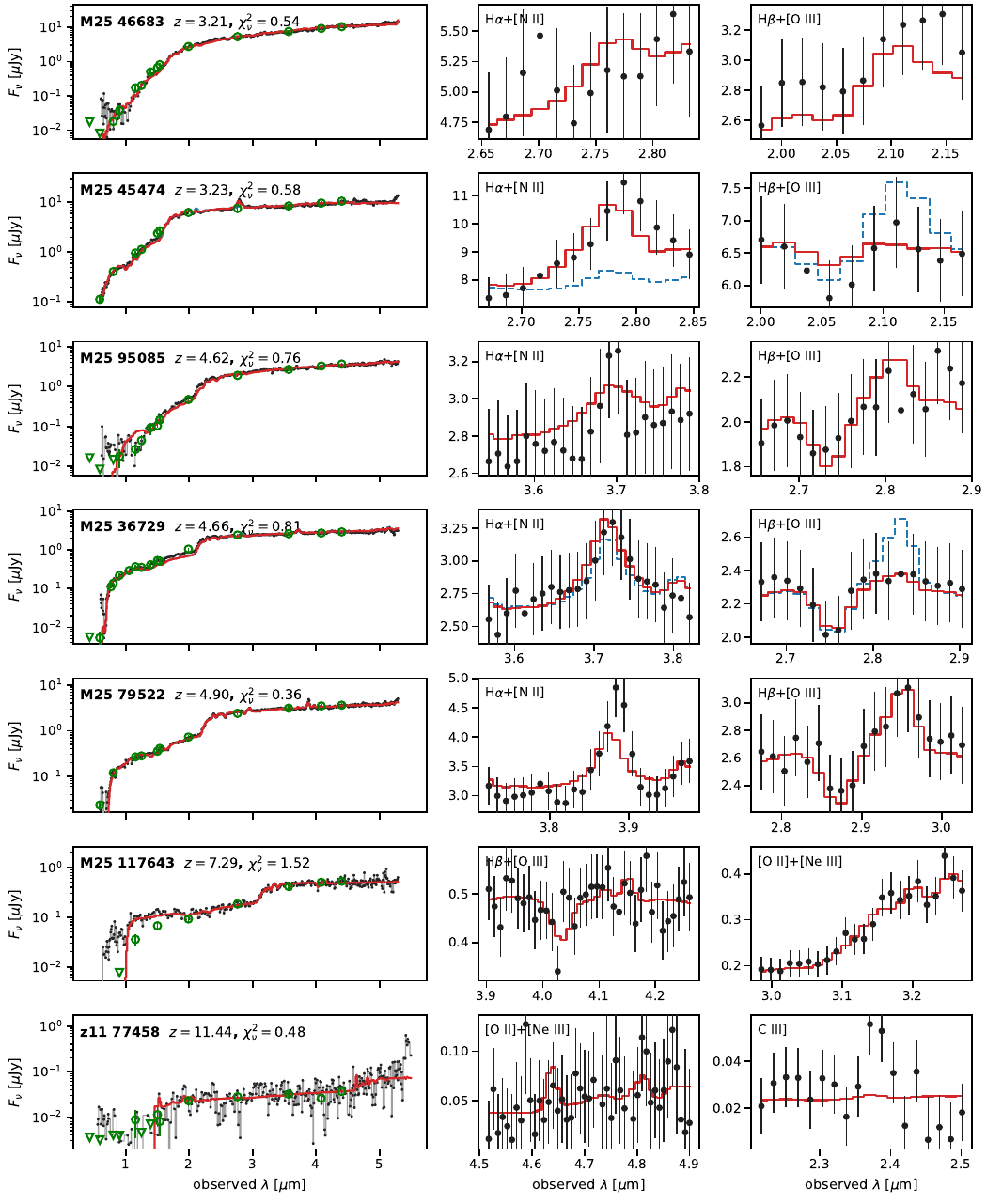}
\caption{As Fig.~\ref{fig:app_j26}, for the six quiescent galaxies from M25 and EGS-z11-R0 (labelled z11~77458; discussed in Sect.~\ref{sec:z11}). For M25~117643 H$\alpha$, and for EGS-z11-R0 also H$\beta$, are beyond the
  detector and bluer windows are shown. The excess of EGS-z11-R0 at $5.40\!-\!5.46\,\mu$m (H$\gamma$ and [O\,\textsc{iii}]\,4363) is at the red end of the prism, where the errors are 5--10 times those at $5\,\mu$m; integrated over the native pixels it is a $1.4\sigma$ excess.}
\label{fig:app_controls}
\end{figure*}

\begin{figure*}
\centering
\includegraphics[width=\textwidth]{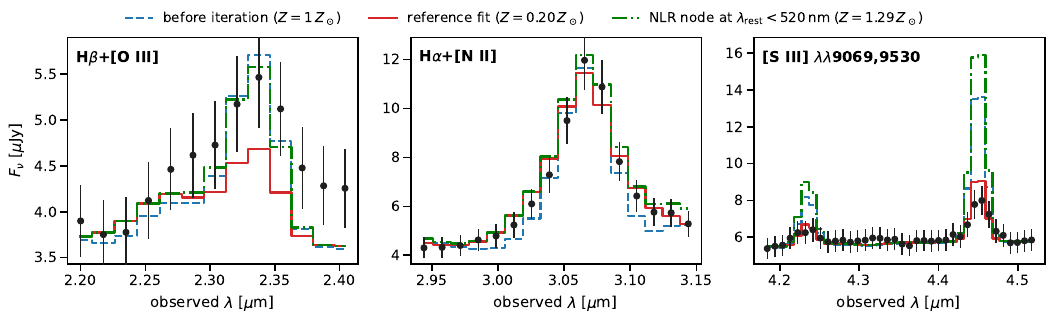}
\caption{Effect of the narrow-line grid selection on T25~16713 ($z=3.67$) across H$\beta+$[O\,\textsc{iii}] (left), H$\alpha+$[N\,\textsc{ii}] (middle), and [S\,\textsc{iii}]\,$\lambda\lambda9069,9530$ (right). Blue dashed step curve: fit before the iteration (\texttt{balmer\_scale}$\,=1$, $Z=1\,Z_\odot$); red solid step curve: reference fit after the iteration, where the full-spectrum narrow-line scan selects $Z=0.20\,Z_\odot$ to suppress the unattenuated [S\,\textsc{iii}]\,$\lambda\lambda9069,9530$ spikes at $4.23$ and $4.45\,\mu$m; green dash-dotted step curve: reference model with the narrow-line $(\log U, Z)$ grid point selected at $\lambda_{\rm rest}<520$\,nm ($Z=1.29\,Z_\odot$, excluding [S\,\textsc{iii}]), which reproduces the [O\,\textsc{iii}] peak while preserving the H$\beta$ and H$\alpha$ profiles.}
\label{fig:app_16713}
\end{figure*}

The full summary of the $\chi^2$ results for every object of the test sample described in Sect.~\ref{sec:valid} is given in Table~\ref{tab:chi2_sources}. Figures~\ref{fig:app_j26}, \ref{fig:app_t25}, and~\ref{fig:app_controls} display the best fits. For each source, the left panel shows the whole prism range; the other two panels are zoom-ins on the two reddest complexes fully covered by the spectrum, in the order H$\alpha+$[N\,\textsc{ii}], H$\beta+$[O\,\textsc{iii}], [O\,\textsc{ii}]$+$[Ne\,\textsc{iii}], C\,\textsc{iii}], Ly$\alpha+$N\,\textsc{v}. The models are drawn as steps, because they are integrated through pseudo-filters, like the data. The red curves are the reference fits (amplitude and width of the broad lines and narrow $(\log U, Z)$ grid point iterated for the ten AGNs, GS-9209 and M25~45474), while the blue dashed curves are the initial fits at $s=1$, $5000\,{\rm km\,s^{-1}}$ and the starting narrow $(\log U, Z)$ grid point. Without the iteration, the model generally reproduces the continuum but falls short at the Balmer peaks and is too wide, most visibly in J26~44683 (Fig.~\ref{fig:app_j26}) and across the T25 sample (notably 33303, 101643 and 48171; Fig.~\ref{fig:app_t25}); apart from M25~45474 the quiescents do not show this (Fig.~\ref{fig:app_controls}). 
At $5000\,{\rm km\,s^{-1}}$ the model profile is resolved (the instrumental FWHM at H$\alpha$ is $1000\!-\!3400\,{\rm km\,s^{-1}}$ at these redshifts), whereas the T25 lines are $1100\!-\!3300\,{\rm km\,s^{-1}}$ wide. After the iteration the H$\alpha$ and H$\beta$ profiles are reproduced to within about one standard deviation at the peak in most objects. We notice that the narrow [O\,\textsc{iii}] remains below the data in several of them (e.g.\ J26~44683), and in T25~16713 and 101643 its peak is lower than before the iteration. We interpret this as a combination of two effects. In T25~101643, the pre-iteration fit compensated for the broad H$\alpha$ deficit by boosting the host star formation rate ($5.0$ against $2.8\,{\rm M}_\odot\,{\rm yr}^{-1}$), which raised host [O\,\textsc{iii}] at the peak while overpredicting its red wing. In T25~16713 ($z=3.67$), instead, the discrepancy stems from a direct tension between optical and near-infrared forbidden lines. Because dust attenuation drops rapidly towards longer wavelengths under prescription~(iii), the model [S\,\textsc{iii}]\,$\lambda\lambda9069,9530$ doublet at observed $4.23\!-\!4.45\,\mu$m suffers far less extinction than [O\,\textsc{iii}]\,$\lambda5007$. To avoid producing unattenuated [S\,\textsc{iii}] spikes that would overshoot the flat observed continuum in the near-infrared, the full-spectrum scan of the narrow-line grid chooses a low metallicity ($Z=0.20\,Z_\odot$), which suppresses the [S\,\textsc{iii}] emissivity at the expense of also suppressing AGN [O\,\textsc{iii}]. As demonstrated in Fig.~\ref{fig:app_16713}, if the narrow-line $(\log U, Z)$ grid point is selected restricting the fit to the optical rest-frame window ($\lambda_{\rm rest}<520$\,nm, excluding [S\,\textsc{iii}]), the grid chooses a supersolar metallicity ($Z=1.29\,Z_\odot$): this fully restores the narrow [O\,\textsc{iii}] peak without altering the broad-plus-narrow H$\beta$ and H$\alpha$ profiles (which are governed primarily by recombination and the broad amplitude). However, this optical-only solution overpredicts the near-infrared [S\,\textsc{iii}] flux, indicating that the standard photoionisation grid with fixed solar S/O cannot simultaneously match both transitions in this object.

\begin{table*}
\caption{Per-object $\chi^2$ (and reduced $\chi^2_\nu$ in parentheses) across the six model configurations of Table~\ref{tab:models}.}
\label{tab:chi2_sources}
\centering\small
\setlength{\tabcolsep}{3.5pt}
\begin{tabular}{lccccccc}
\hline\hline
Target & $z$ & (a) Lines off & (b) Trapezoids & (c) Unscaled & (d) Amplitude & (e) Reference & (f) Dual Balmer \\
 & & $\chi^2$ ($\chi^2_\nu$) & $\chi^2$ ($\chi^2_\nu$) & $\chi^2$ ($\chi^2_\nu$) & $\chi^2$ ($\chi^2_\nu$) & $\chi^2$ ($\chi^2_\nu$) & $\chi^2$ ($\chi^2_\nu$) \\
\hline
\multicolumn{8}{l}{\emph{Broad-line AGNs ($N=10$; \citealt{Taylor2025}; \citealt{Juodzbalis2026})}} \\[2pt]
J26~2285            & 3.240 &  732.7 (1.76) &  774.3 (1.86) & 649.8 (1.56) & 638.1 (1.53)          & 599.2 (1.44)          & 608.5 (1.46) \\
J26~18276           & 5.233 &  566.8 (1.54) &  476.4 (1.29) & 432.9 (1.18) & 419.8 (1.14)          & 363.8 (0.99)          & 369.8 (1.00) \\
J26~28818           & 6.678 &  816.6 (2.11) &  682.2 (1.76) & 639.6 (1.65) & 598.9 (1.55)          & 524.4 (1.36)          & 522.2 (1.35) \\
J26~40132           & 5.930 &  893.2 (2.17) &  897.1 (2.18) & 684.8 (1.66) & 675.0 (1.64)          & 597.9 (1.45)          & 611.4 (1.48) \\
J26~44683           & 3.663 & 1007.7 (2.45) & 1114.3 (2.70) & 971.1 (2.36) & 918.3 (2.23)          & 836.5 (2.03)          & 859.5 (2.09) \\
T25~16713           & 3.670 &  911.4 (2.19) &  998.4 (2.39) & 901.2 (2.16) & 901.2$^\dagger$ (2.16) & 778.1 (1.87)         & 901.2$^\dagger$ (2.16) \\
T25~16851           & 5.268 &  517.4 (1.28) &  532.3 (1.32) & 455.6 (1.13) & 455.6$^\dagger$ (1.13) & 436.8 (1.08)         & 443.1 (1.10) \\
T25~33303           & 4.542 &  616.6 (1.61) &  569.5 (1.49) & 545.4 (1.43) & 456.7 (1.20)          & 309.1 (0.81)          & 355.9 (0.93) \\
T25~48171           & 4.966 &  863.1 (2.20) &  634.6 (1.62) & 609.6 (1.55) & 551.1 (1.41)          & 443.6 (1.13)          & 472.9 (1.21) \\
T25~101643          & 3.964 &  437.7 (1.09) &  486.6 (1.22) & 457.0 (1.14) & 427.8 (1.07)          & 379.3 (0.95)          & 384.3 (0.96) \\[2pt]
\multicolumn{2}{l}{$\sum\chi^2$ (BLAGNs)} & 7363.2 & 7165.8 & 6347.0 & 6042.6 & 5268.6 & 5528.7 \\
\multicolumn{2}{l}{$\chi^2_\nu$ range (BLAGNs)} & 1.09--2.45 & 1.22--2.70 & 1.13--2.36 & 1.07--2.23 & 0.81--2.03 & 0.93--2.16 \\[2pt]
\hline
\multicolumn{8}{l}{\emph{Quiescent galaxies ($N=6$; \citealt{Merlin2025})}} \\[2pt]
M25~36729 (GS-9209) & 4.660 & 204.8 (0.50) & 340.2 (0.83) & 335.4 (0.82) & 335.4$^\dagger$ (0.82) & 330.7 (0.81)          & 335.4$^\dagger$ (0.82) \\
M25~45474           & 3.230 & 241.5 (0.58) & 292.9 (0.70) & 281.6 (0.68) & 262.6 (0.63)          & 242.3 (0.58)          & 281.6$^\dagger$ (0.68) \\
M25~46683           & 3.210 & 159.5 (0.39) & 230.3 (0.57) & 219.7 (0.54) & 219.7$^\dagger$ (0.54) & 219.7$^\dagger$ (0.54) & 219.7$^\dagger$ (0.54) \\
M25~79522           & 4.900 & 181.6 (0.44) & 154.4 (0.38) & 149.4 (0.36) & 149.4$^\dagger$ (0.36) & 149.4$^\dagger$ (0.36) & 149.4$^\dagger$ (0.36) \\
M25~95085           & 4.620 & 300.6 (0.77) & 303.6 (0.78) & 297.0 (0.76) & 297.0$^\dagger$ (0.76) & 297.0$^\dagger$ (0.76) & 297.0$^\dagger$ (0.76) \\
M25~117643          & 7.290 & 618.1 (1.51) & 618.9 (1.52) & 618.3 (1.52) & 618.3$^\dagger$ (1.52) & 618.3$^\dagger$ (1.52) & 618.3$^\dagger$ (1.52) \\[2pt]
\multicolumn{2}{l}{$\sum\chi^2$ (Quiescent)} & 1706.1 & 1940.4 & 1901.4 & 1882.5 & 1857.4 & 1901.4 \\
\multicolumn{2}{l}{$\chi^2_\nu$ range (Quiescent)} & 0.39--1.51 & 0.38--1.52 & 0.36--1.52 & 0.36--1.52 & 0.36--1.52 & 0.36--1.52 \\
\hline
\end{tabular}
\tablefoot{Configurations (a)--(f) match Table~\ref{tab:models}: (a) AGN lines off (\texttt{add\_lines}$\,=0$); (b) original trapezoid pseudo-filters without LSF; (c) LSF-broadened bands with unscaled lines ($s=1$, starting width $5000\,{\rm km\,s^{-1}}$, starting narrow-line $(\log U, Z)$ grid point); (d) broad Balmer amplitude $s$ iterated at fixed $5000\,{\rm km\,s^{-1}}$; (e) reference fits (broad $s$, FWHM, and narrow-line $(\log U, Z)$ grid point iterated); (f) dual Balmer scaling ($s_{\rm broad}$ and $s_{\rm nlr}$ iterated). Values marked with $^\dagger$ were not iterated and retain their configuration~(c) solution. Subsample sums $\sum\chi^2$ are computed before rounding and match Table~\ref{tab:models} (individual rounded entries may differ by $0.1$ in the sum).}
\end{table*}

%-------------------------------------------------------------------
\section{Optional narrow Balmer scaling and diagnostic diagrams}
\label{app:diagnostics}

Standard emission-line diagnostic diagrams rely on narrow emission lines to distinguish the dominant ionisation mechanism (stellar photoionisation versus AGN accretion or shocks), because the broad permitted lines of type-1 AGNs originate from dense, compact gas under very different physical conditions. In medium- and high-resolution spectroscopy, the broad lines can be spectrally separated and subtracted; at NIRSpec prism resolution, however, the unresolved narrow core and the broad line peak are blended into the same pseudo-filter channels. As an optional diagnostic mode (disabled by default, as it is non-physically motivated and breaks the photoionisation line ratios; Sect.~\ref{sec:open}), CIGALE-spec implements a second scaling factor $s_{\rm nlr}$, initialised at $1.0$, which multiplies the four narrow Balmer lines while leaving forbidden transitions unchanged. When enabled, the post-fit decomposition isolates the narrow Balmer template $n$ alongside the broad template $b$, sets $r=m-b-n$, and solves
\begin{equation}
  d_j - r_j \simeq x\,b_j + y\,n_j
  \label{eq:xy}
\end{equation}
by non-negative least squares, with uncertainties and correlation from the $2\times2$ Fisher matrix. Objects with $|x-1|>2\sigma_x$ or $|y-1|>2\sigma_y$ are refitted, updating each factor only when its own amplitude differs from unity by more than $1\sigma$ (to prevent near-degenerate solutions from zeroing out a component) while holding the broad width and narrow $(\log U, Z)$ grid point fixed. As discussed in Sect.~\ref{sec:balmer}, allowing $s_{\rm nlr}$ to vary freely alongside the broad factor introduces a severe mathematical degeneracy in Eq.~(\ref{eq:xy}): the fit preferentially dumps the Balmer deficit into the narrower component (median $s_{\rm nlr} = 6.2$), suppressing the broad lines to unphysically low amplitudes.

\begin{figure*}
\centering
\includegraphics[width=0.9\textwidth]{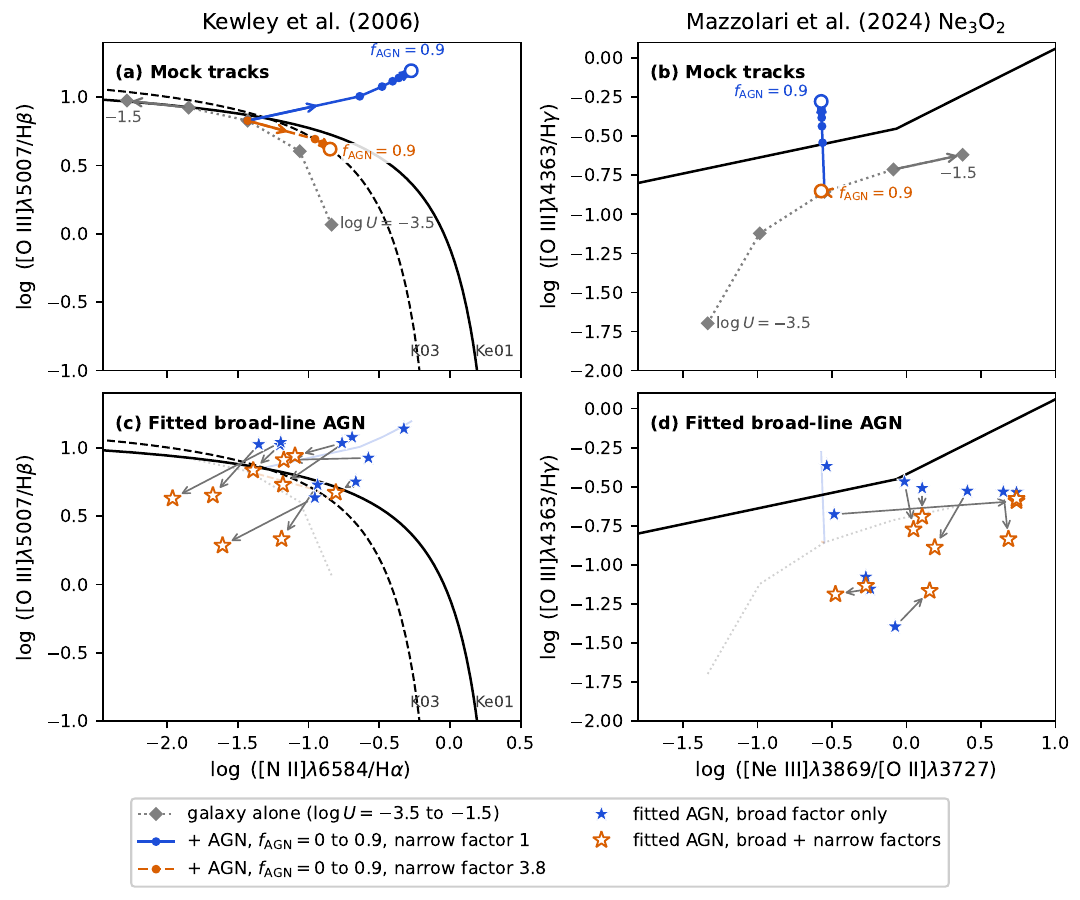}
\caption{Narrow-line ratios (host nebular plus narrow AGN lines, excluding broad lines) in the BPT diagram of \citet{Kewley2006} ($\log([\mathrm{O}\,\textsc{iii}]\,\lambda5007/\mathrm{H}\beta)$ vs $\log([\mathrm{N}\,\textsc{ii}]\,\lambda6583/\mathrm{H}\alpha)$; left column; dashed curve: K03 demarcation; solid curve: Ke01 demarcation) and in the $\mathrm{Ne}_3\mathrm{O}_2$ diagram of \citet{Mazzolari2024} ($\log([\mathrm{O}\,\textsc{iii}]\,\lambda4363/\mathrm{H}\gamma)$ vs $\log([\mathrm{Ne}\,\textsc{iii}]\,\lambda3869/[\mathrm{O}\,\textsc{ii}]\,\lambda3727)$; right column; solid curve: AGN demarcation). Top panels: mock tracks for the star-forming galaxy alone (fixed nebular metallicity $Z=0.004$, $\log U=-3.5$ to $-1.5$, grey dotted curves and diamonds) and for the same galaxy with an edge-on AGN (at the starting narrow-line grid point $Z=Z_\odot$, $\log U=-2.5$; $f_{\rm AGN}=0$ to 0.9, open circle at 0.9), without (solid blue) and with (dashed orange) a narrow Balmer factor of $s_{\rm nlr}=3.8$; arrows indicate the direction of increasing $\log U$ and $f_{\rm AGN}$. Bottom panels: best models of the ten broad-line AGNs with the broad factor only (filled blue stars) and with broad and narrow factors free (open orange stars, connected by arrows showing the displacement caused by $s_{\rm nlr}$).}
\label{fig:diagnostics}
\end{figure*}

Figure~\ref{fig:diagnostics} illustrates the consequences of this artificial narrow Balmer boost on two standard diagnostic diagrams: the optical BPT diagram of \citet{Kewley2006} ($\log([\mathrm{O}\,\textsc{iii}]\,\lambda5007/\mathrm{H}\beta)$ vs $\log([\mathrm{N}\,\textsc{ii}]\,\lambda6583/\mathrm{H}\alpha)$; left column), and the rest-frame UV/optical $\mathrm{Ne}_3\mathrm{O}_2$ diagram of \citet{Mazzolari2024} ($\log([\mathrm{O}\,\textsc{iii}]\,\lambda4363/\mathrm{H}\gamma)$ vs $\log([\mathrm{Ne}\,\textsc{iii}]\,\lambda3869/[\mathrm{O}\,\textsc{ii}]\,\lambda3727)$; right column), designed for high-redshift JWST targets where [N\,\textsc{ii}] and H$\alpha$ fall outside the spectral coverage or are suppressed in metal-poor gas. In all panels, line ratios are evaluated exclusively on the narrow components (host nebular plus narrow AGN emission, excluding broad lines).

The physical origin of the distortion is straightforward: while the narrow-line photoionisation grid enforces physically consistent line ratios across all transitions, $s_{\rm nlr}$ selectively multiplies only the four narrow Balmer lines (H$\alpha$, H$\beta$, H$\gamma$, H$\delta$), leaving all collisionally excited forbidden lines unchanged. Consequently, any diagnostic ratio carrying a Balmer line in the denominator is suppressed by a factor of $s_{\rm nlr}$ (weighted by the relative host and AGN contributions), driving the model coordinates downwards and towards the left.

The top panels of Fig.~\ref{fig:diagnostics} illustrate this effect on synthetic tracks. A mock star-forming galaxy (age 129\,Myr, constant SFH scaled to $10\,{\rm M}_\odot\,{\rm yr}^{-1}$, $M_\star=10^9\,{\rm M}_\odot$, \citealt{BC03} models, nebular $Z=0.004$ and $n_e=100\,{\rm cm^{-3}}$, $E(B-V)_{\rm lines}=0.3$\,mag) traces a standard star-forming sequence as $\log U$ varies from $-3.5$ to $-1.5$ (grey dotted curves and diamonds). Adding an edge-on AGN component (\texttt{skirtor2016}, $oa=40^\circ$, $i=90^\circ$, polar $E(B-V)=0.03$\,mag, narrow-line grid at its starting $(\log U, Z)$ grid point, $C=0.1$, prescription~(iii)) in steps of $\Delta f_{\rm AGN}=0.1$ with standard narrow ratios ($s_{\rm nlr}=1.0$, solid blue curves) immediately drives the line ratios into the AGN regime, crossing the theoretical maximum starburst line of \citet{Kewley2001} (Ke01) and the \citet{Mazzolari2024} demarcation from the very first step ($f_{\rm AGN}=0.1$). In stark contrast, applying a typical narrow Balmer factor of $s_{\rm nlr}=3.8$ (dashed orange curves) completely conceals the active nucleus: the track is pulled back down into the star-forming locus, closely following the empirical \citet{Kauffmann2003} (K03) demarcation in the BPT diagram and staying $\sim0.3$\,dex below the \citet{Mazzolari2024} boundary even when the AGN contributes $90\%$ of the bolometric luminosity ($f_{\rm AGN}=0.9$).

The bottom panels show the observed sample of ten broad-line AGNs. Under the reference fits, where only the broad Balmer lines are scaled ($s_{\rm broad}$ free, $s_{\rm nlr}=1$; filled blue stars), the narrow-line ratios place the objects in the composite or AGN excitation regimes. When the two-amplitude iteration is allowed to vary $s_{\rm nlr}$ freely (open orange stars, connected by grey arrows), the fitted values of $s_{\rm nlr}$ induce severe artificial displacements: $[\mathrm{O}\,\textsc{iii}]\,\lambda5007/\mathrm{H}\beta$ drops from initial values of $\sim10\!-\!15$ down to $0.4\!-\!7.6$, while $[\mathrm{N}\,\textsc{ii}]\,\lambda6583/\mathrm{H}\alpha$ drops to $0.01\!-\!0.27$, displacing the AGNs into the region of metal-poor, star-forming H\,\textsc{ii} regions.

Because narrow Balmer scaling breaks the physical self-consistency of the photoionisation models, these displaced positions are purely numerical artefacts of the low-resolution prism degeneracy. Combined with the direct contradiction against independent medium-resolution NIRSpec/G395M grating decompositions (where the two-amplitude refits underestimate the broad-to-narrow H$\alpha$ ratio by factors of $3.5\!-\!19$; Sect.~\ref{sec:literature} and Fig.~\ref{fig:broadnarrow}), this confirms that narrow Balmer rescaling must remain disabled by default.

\section{Technical reference}
\label{app:tech}

\subsection{Installation and files modified with respect to CIGALE-spec}
\label{app:tech_files}

CIGALE-AGNspec is distributed as a complete installation of CIGALE-spec, including the raw data from which the model database is built. It is installed in a Python virtual environment with
\begin{verbatim}
  python3 -m venv .venv
  source .venv/bin/activate
  pip install numpy scipy astropy \
      matplotlib configobj h5py \
      rich sympy
  python setup.py build
  pip install --no-build-isolation -e .
  pcigale-filters spec prism --lsf 1.0
\end{verbatim}
where \texttt{python setup.py build} builds the model database and the last command adds the LSF-broadened pseudo-filters of the NIRSpec prism to the filter database (Appendix~\ref{app:tech_balmer}). Table~\ref{tab:files} lists the files that differ from CIGALE-spec. In addition, the package makes the base modules compatible with NumPy~2 and recent versions of setuptools, fixes two minor issues of the base code (in \texttt{nebular} and \texttt{sfh\_stochasticity\_physgaussproc}), and includes a test suite (\texttt{tests/test\_agn\_lines.py}).

\begin{table*}
\caption{Files of CIGALE-AGNspec modified or added with respect to CIGALE-spec.}
\label{tab:files}
\centering\footnotesize
\begin{tabular}{p{0.3\textwidth}p{0.64\textwidth}}
\hline\hline
File path (relative to repository root) & Summary of changes \\
\hline
\texttt{pcigale/\allowbreak sed\_modules/\allowbreak skirtor2016.py} &
  Implements the 18 BLR emission lines, the built-in and tabulated NLR lines
  (\texttt{nlr\_table}), the H$\beta$ normalisations (\texttt{hb\_anchor},
  \texttt{hb\_cover}), the smooth viewing-angle weight
  $f_{\rm BLR}(i, oa)$, the three narrow-line extinction prescriptions
  (\texttt{nlr\_ext\_mode}, \texttt{nlr\_ext\_frac}), the broad and narrow Balmer
  scaling factors (\texttt{balmer\_scale}, \texttt{nlr\_balmer\_scale}), the single-pass
  wavelength grid refinement, and the new output info keys and SED contributions. \\
\texttt{pcigale/\allowbreak sed/\allowbreak \_\_init\_\_.py} &
  Adds \texttt{SED.refine\_wavelength\_grid()} and an in-place fast path in
  \texttt{SED.add\_contribution\_AGNlines()}; includes \texttt{agn.blr\_fwhm} and
  \texttt{agn.nlr\_fwhm} in the filter-resampling cache key of
  \texttt{SED.compute\_fnu()} to prevent cache collisions when line widths vary. \\
\texttt{pcigale/\allowbreak sed/\allowbreak utils.py} &
  Adds \texttt{line\_sampling()} ($\pm 4\sigma$, 15 points per line) and
  \texttt{refine\_lumin\_grid()}; implements exact bin-integrated Gaussian profiles
  via \texttt{scipy.special.erf} in \texttt{rebuild\_line\_on\_grid()}; keys the
  interpolation cache of \texttt{quick\_interp\_lum()} on array byte hashes. \\
\texttt{pcigale/\allowbreak sed\_modules/\allowbreak redshifting.py} &
  Keys the IGM transmission cache on the byte hash of \texttt{sed.wavelength\_grid}
  rather than its length alone, ensuring exact IGM absorption on refined grids. \\
\texttt{pcigale/\allowbreak session/\allowbreak configuration.py} &
  Reads \texttt{spec\_snr\_min} from \texttt{pcigale.ini} during \texttt{pcigale genconf}
  and passes it to \texttt{read\_prism()}; fixes column-replacement bugs when updating
  existing spectral columns in input catalogues. \\
\texttt{pcigale/\allowbreak utils/\allowbreak read\_prism.py} &
  Adds the configurable \texttt{spec\_snr\_min} threshold (default \texttt{0.1}, or
  \texttt{None} to disable censoring of low-S/N and negative pixels) when resampling
  spectra onto the pseudo-filter grid, and generalises \texttt{new\_wavegrid()} to build grids for arbitrary dispersers (grisms or gratings) from their dispersion column \texttt{Dlambda} while preserving the 512-pixel NIRSpec prism grid for backward compatibility. \\
\texttt{pcigale/\allowbreak managers/\allowbreak observations.py} &
  Fixes serialisation of wide observation tables ($>900$ columns, typical of combined
  photometric and 512-band spectroscopic catalogues) into \texttt{observations.h5}, and generalises filter checks to accept any \texttt{*\_Band\_*} spectroscopic prefix. \\
\texttt{pcigale\_filters/\allowbreak \_\_init\_\_.py} &
  Adds \texttt{lsf\_broadened()} and extends \texttt{add\_spec()} and the
  \texttt{pcigale-filters spec} CLI with \texttt{-{}-lsf}, \texttt{-{}-prefix},
  \texttt{-{}-profile}, \texttt{-{}-eta}, \texttt{-{}-lsf-file}, \texttt{-{}-morph}, and \texttt{-{}-disp-file} (sharing \texttt{new\_wavegrid()} from \texttt{read\_prism.py} and defaulting prefixes to \texttt{<mode>} or \texttt{<mode>lsf}). \\
\texttt{pcigale\_plots/\allowbreak \_\_init\_\_.py} &
  Updates CLI argument handling and worker initialisation for spectroscopic SED plots. \\
\texttt{pcigale\_plots/\allowbreak plot\_types/\allowbreak sed/\allowbreak \_\_init\_\_.py} &
  Plots the AGN line contributions, supports reading column-wise \texttt{observations.h5}
  files with $>900$ bands, and retains negative observed spectral fluxes when writing
  \texttt{<id>\_ObsSpec\_model.dat}. \\
\texttt{pcigale\_plots/\allowbreak plot\_types/\allowbreak chi2/} and \texttt{pdf/\allowbreak \_\_init\_\_.py} &
  Fix \texttt{h5py} imports and the reading of \texttt{observations.h5}, and respect custom \texttt{-{}-outdir} paths. \\
\texttt{balmer\_correction.py} &
  Standalone post-processing and iterative refitting utility implementing the level-1
  and level-2 broad (\texttt{balmer\_scale}) and optional narrow
  (\texttt{nlr\_balmer\_scale}, via \texttt{-{}-narrow}) Balmer calibrations, as well as the
  broad-line width scan and locally refined conditional $1\sigma$ ($\Delta\chi^2=1$) FWHM uncertainty estimation (\texttt{-{}-width}, default; reporting \texttt{fwhm\_prof} and \texttt{fwhm\_1sig} at both levels). \\
\texttt{pcigale/\allowbreak data/\allowbreak agn\_nlr/} &
  Narrow-line grid of this work (\texttt{agn\_nlr\_grid.dat});
  \texttt{cloudy\_grid\_to\_nlr.py} (repository root) converts \textsc{Cloudy} grids to this format. \\
\texttt{pcigale/\allowbreak data/\allowbreak spectro/} &
  NIRSpec prism dispersion table (\texttt{jwst\_nirspec\_prism\_disp.fits}) and
  tabulated resolving power $R(\lambda)$ extracted from \texttt{msafit}
  forward modelling for point-like and uniformly illuminated sources
  (\texttt{msafit\_prism\_lsf.dat}; Sect.~\ref{sec:lsf}), usable via \texttt{pcigale-filters spec prism -{}-lsf-file}. \\
\texttt{pcigale/\allowbreak sed\_modules/\allowbreak sfhNlevels\_*.py} &
  Non-parametric star formation histories in lookback-time bins (\texttt{sfhNlevels\_JWST}, used in this work, \texttt{sfhNlevels\_JWST\_lin}, \texttt{sfhNlevels\_flat}, \texttt{sfhNlevels\_flat\_log}). \\
\texttt{database\_builder/\allowbreak filters/\allowbreak hst/} &
  HST ACS/WFC, WFC3/IR and WFC3/UVIS2 filter curves from the SVO Filter Profile Service (\url{http://svo2.cab.inta-csic.es/theory/fps/}; \texttt{hst.acs.wfc.*}, \texttt{hst.wfc3.ir.*}, \texttt{hst.wfc3.uvis2.*}). \\
\texttt{setup.py} &
  Adds the \texttt{h5py} and \texttt{sympy} dependencies and installs the narrow-line grid and the spectroscopic data files. \\
\hline
\end{tabular}
\end{table*}

\subsection{New configuration parameters in \texttt{pcigale.ini}}
\label{app:tech_ini}

All new parameters have fallback defaults, so existing \texttt{pcigale.ini} files remain valid (Table~\ref{tab:ini_params}).

\begin{table*}
\caption{New configuration parameters in \texttt{pcigale.ini}. The first entry belongs to the top-level general section (used by \texttt{pcigale genconf}); all remaining entries belong to
    \texttt{[[skirtor2016]]} under \texttt{[sed\_modules\_params]} and are active only when \texttt{add\_lines = 1}. The defaults are those of the module; the fits of this paper use
    \texttt{hb\_anchor}$\,=\,2$, \texttt{hb\_cover}$\,=\,0.1$, \texttt{blr\_fwhm}$\,=\,5000\,\mathrm{km\,s^{-1}}$, \texttt{nlr\_fwhm}$\,=\,500\,\mathrm{km\,s^{-1}}$,
    \texttt{nlr\_ext\_mode}$\,=\,2$, \texttt{nlr\_ext\_frac}$\,=\,0,\,0.5,\,1$ and \texttt{nlr\_table}$\,=\,$\texttt{agn\_nlr\_grid.dat} at its starting $(\log U, Z)$ grid point
    (Sects.~\ref{sec:norm} and~\ref{sec:overview_results}).}
\label{tab:ini_params}
\centering\footnotesize
\begin{tabular}{lllp{0.45\textwidth}}
\hline\hline
Parameter & Type / Range & Default & Description \\
\hline
\multicolumn{4}{l}{\emph{Top-level spectroscopic configuration (\texttt{pcigale genconf})}} \\
\texttt{spec\_snr\_min} & float or \texttt{none} & \texttt{0.1} &
  Minimum pixel signal-to-noise threshold when resampling observed spectra onto the pseudo-filter grid. Pixels with $F_\nu \le \mathtt{spec\_snr\_min}\times\sigma$ (including negative fluxes) are masked as \texttt{-9999}. Setting \texttt{none} retains all pixels with $\sigma > 0$. \\[4pt]
\multicolumn{4}{l}{\emph{Module \texttt{[[skirtor2016]]} (\texttt{[sed\_modules\_params]})}} \\
\texttt{add\_lines} & integer $\{0, 1\}$ & \texttt{0} &
  Master switch for the AGN emission-line extension (\texttt{0}: continuum only, exactly reproducing original CIGALE-spec; \texttt{1}: adds the AGN emission lines). \\
\texttt{blr\_fwhm} & list of floats ($\ge 0$) & \texttt{3000.0} &
  Full width at half maximum of the broad emission lines, in $\mathrm{km\,s^{-1}}$. If set to \texttt{0}, the width is derived from the mid-IR luminosity via \citet{Runnoe2012} using \texttt{f\_Edd} (meaningful only if the SFH module is
  not normalised to $1\,{\rm M}_\odot$). \\
\texttt{f\_Edd} & list of floats ($> 0$) & \texttt{0.1} &
  Eddington ratio $L_{\rm bol}/L_{\rm Edd}$ used to estimate $M_{\rm BH}$ and the BLR line width when \texttt{blr\_fwhm = 0}. Ignored when $\mathtt{blr\_fwhm} > 0$. \\
\texttt{nlr\_fwhm} & list of floats ($> 0$) & \texttt{500.0} &
  Full width at half maximum of the narrow emission lines, in $\mathrm{km\,s^{-1}}$. \\
\texttt{nlr\_ext\_mode} & integer $\{0, 1, 2\}$ & \texttt{0} &
  Narrow-line extinction prescription (Sect.~\ref{sec:ext}). \texttt{0}: prescription (i), a fraction \texttt{nlr\_ext\_frac} of the polar-dust optical depth, applied only along type-1 lines of sight ($i \le 90^\circ - oa$). \texttt{1}: prescription (ii), host nebular-line attenuation ($E(B-V)_{\rm lines}$ from \texttt{dustatt\_modified\_starburst}) at all orientations (\texttt{nlr\_ext\_frac} ignored). \texttt{2}: prescription (iii), both screens in series at all orientations. \\
\texttt{nlr\_ext\_frac} & list of floats $[0, 1]$ & \texttt{0.0} &
  Fraction of the polar-dust extinction (in magnitudes) applied to the narrow lines in modes \texttt{0} and \texttt{2} (\texttt{0.0}: unattenuated by polar dust; \texttt{1.0}: same polar-dust optical depth as the accretion disk and BLR). \\
\texttt{hb\_anchor} & integer $\{0, 1, 2\}$ & \texttt{0} &
  Normalisation of the lines (Sect.~\ref{sec:norm}). \texttt{0}: host dust luminosity in the $20.8\!-\!26.1\,\mu\mathrm{m}$ band times $f_{\rm AGN}/(1-f_{\rm AGN})$, divided by 16.5063 (or by the \texttt{\_NORM\_MIR}
  column of \texttt{nlr\_table}); \texttt{1}: as 0, with the band luminosity of the AGN component only; \texttt{2}: Eq.~(\ref{eq:anchor}), which needs an \texttt{nlr\_table} with a \texttt{\_NORM\_1215} column (the continuum at Ly$\alpha$, 1216\,\AA\ in the text). \\
\texttt{hb\_cover} & list of floats $[0, 1]$ & \texttt{0.3} &
  Covering factor $C$ of Eq.~(\ref{eq:anchor}), used with \texttt{hb\_anchor = 2}. \\
\texttt{nlr\_table} & string & empty &
  File in \texttt{pcigale/data/agn\_nlr/} with the narrow-line ratios on a grid of $\log U$, $Z$ and optionally $\log({\rm N/O})$; empty: built-in list. \\
\texttt{nlr\_logU}, \texttt{nlr\_Z}, \texttt{nlr\_NO} & lists of floats & $-2.5$, 1.0, $-0.875$ &
  Grid point of \texttt{nlr\_table} (interpolated); set per object by \texttt{balmer\_correction.py -{}-nlr-table}. \\
\texttt{blr\_scale} & list of floats ($\ge 0$) & \texttt{1.0} &
  Factor on all broad lines (\texttt{balmer\_correction.py -{}-all-broad}). \\
\texttt{blr\_rim\_width} & list of floats ($\ge 0$) & \texttt{0.0} &
  If $>0$, centres the transition of Eq.~(\ref{eq:fblr}) at the rim of the torus, with this width in degrees. \\
\texttt{balmer\_scale} & list of floats ($\ge 0$) & \texttt{1.0} &
  Factor $s$ applied to the four broad Balmer lines (Sect.~\ref{sec:balmer_scale}). Set per object by \texttt{balmer\_correction.py -{}-level 2}. \\
\texttt{nlr\_balmer\_scale} & list of floats ($\ge 0$) & \texttt{1.0} &
  Optional factor $s_{\rm nlr}$ applied to the four narrow Balmer lines (Appendix~\ref{app:diagnostics}), leaving forbidden lines unchanged. Set per object by \texttt{balmer\_correction.py -{}-narrow -{}-level 2}. \\
\hline
\end{tabular}
\end{table*}

With \texttt{add\_lines = 1}, the module outputs the intrinsic luminosity of every line in W (\texttt{agn.BLR\_<line>\_luminosity}, 18 keys; \texttt{agn.NLR\_<line>\_luminosity}, up to 111 keys; e.g.\ \texttt{Halpha6563}, \texttt{OIII5007}), the 20.8--26.1\,$\mu$m luminosity of the host, \texttt{agn.L\_MIPS24um} (the anchor of \texttt{hb\_anchor}$\,=0$), $\lambda L_\lambda(24\,\mu{\rm m})$ of the AGN component, \texttt{agn.lambdaL24um} (from which the bolometric luminosity of \citet{Runnoe2012} is computed after the fit, being non-linear in the normalisation of the model), and \texttt{agn.blr\_frac}, \texttt{agn.blr\_scale}, \texttt{agn.blr\_rim\_width}, \texttt{agn.blr\_fwhm}, \texttt{agn.nlr\_fwhm}, \texttt{agn.nlr\_ext\_frac}, \texttt{agn.balmer\_scale},
\texttt{agn.nlr\_balmer\_scale}, \texttt{agn.nlr\_logU}, \texttt{agn.nlr\_Z}, \texttt{agn.nlr\_NO}, \texttt{agn.hb\_norm} and \texttt{agn.hb\_cover}, which can be listed under \texttt{variables} in
\texttt{[analysis\_params]}. In \texttt{<id>\_best\_model.fits} each line is a separate column (\texttt{agn.SKIRTOR2016\_BLR\_<line>} or \texttt{agn.SKIRTOR2016\_NLR\_<line>}). As noted in Sect.~\ref{sec:profiles}, stellar \texttt{nebular} lines are both added to the SED spectrum and stored in \texttt{sed.lines}, whereas AGN lines contribute directly to the SED spectrum (entering photometric and spectroscopic pseudo-filters as well as \texttt{linefilter.*}) without populating \texttt{sed.lines}; consequently, tabulated \texttt{line.*} observables in the input catalogue only read the stellar \texttt{nebular} dictionary and should not be mixed with \texttt{add\_lines = 1}.

\subsection{Pseudo-filter generation and post-fit Balmer calibration}
\label{app:tech_balmer}

The broadened pseudo-filters are added once to the filter database:
\begin{verbatim}
  pcigale-filters spec prism --lsf 1.0
\end{verbatim}
which stores \texttt{prismlsf\_Band\_000}\dots\texttt{prismlsf\_Band\_511}
alongside the original \texttt{prism\_Band\_*}. Further options:
\texttt{-{}-disp-file FILE} (to specify a dispersion table for other instruments such as grisms or gratings, otherwise read from \texttt{spectral\_res\_file} in \texttt{pcigale.ini}, defaulting to the NIRSpec prism table);
\texttt{-{}-prefix NAME} (defaulting to \texttt{<mode>} or \texttt{<mode>lsf} when \texttt{-{}-lsf} is set); \texttt{-{}-profile \{topup,pixel,voigt\}} (Gaussian
top-up of the trapezoid, default; a detector pixel convolved with a Gaussian; a
pseudo-Voigt kernel with Lorentzian weight \texttt{-{}-eta}, default 0.3);
\texttt{-{}-lsf-file FILE} and \texttt{-{}-morph \{point,uniform\}} to use an
external resolving-power table such as \texttt{msafit\_prism\_lsf.dat}.

The Balmer rescaling is implemented in \texttt{balmer\_correction.py}:
\begin{verbatim}
  # Level 1 (post-fit amplitude, width 
  # and (logU, Z) point): 
  python3 balmer_correction.py <out_dirs...>

  # Level 2 (iterated refits):
  python3 balmer_correction.py --level 2 \
      --src <src_dirs...> \
      --workdir <work_dir> \
      [--narrow] [--fixed-width] \
      [--nlr-table FILE|none] [--all-broad] \
      [--sigma 2] [--tol 1] \
      [--max-iter 3] [--cores 16] \
      <out_dirs...>
\end{verbatim}
The script finds the minimum-$\chi^2$ block of each object among the given
output directories, reads band names and \texttt{additionalerror} from its
\texttt{pcigale.ini}, and prints the level-1 table or runs the level-2 refits in
subdirectories of \texttt{-{}-workdir}. \texttt{-{}-narrow} activates the
two-amplitude solver; \texttt{-{}-width} (the default) scans the broad-line FWHM in $250\,{\rm km\,s^{-1}}$ steps at each
iteration and refines locally in $25\,{\rm km\,s^{-1}}$ steps to report the continuous profile minimum (\texttt{fwhm\_prof}) and conditional $1\sigma$ ($\Delta\chi^2=1$) interval (\texttt{fwhm\_1sig}) in both level-1 and level-2 outputs, while \texttt{-{}-fixed-width} keeps the FWHM as fitted; \texttt{-{}-nlr-table} (default \texttt{auto}: the table of the fit, if it has one) chooses the $(\log U, Z)$ grid point of the narrow-line grid at each
iteration, and \texttt{-{}-nlr-table none} keeps the ratios as fitted; \texttt{-{}-all-broad} applies the factor to all broad lines.

\subsection{Sanity checks}
\label{app:verif}

\emph{Backward compatibility.} With \texttt{add\_lines}$\,=0$ the module reproduces the previous continuum exactly.

\emph{Flux conservation and profiles.} On the best models of a test run with $4.3\times10^4$ models, the integral of each line matches its nominal luminosity to $5.9\times10^{-14}$ (worst case), and the components sum to the total SED to $1.1\times10^{-14}$. The FWHM measured on the synthetic spectra is 2995 and $503\,{\rm km\,s^{-1}}$ for inputs of 3000 and $500\,{\rm km\,s^{-1}}$.

\emph{Equivalence of the two convolutions.} Integrating best-fit models through the broadened bands, or convolving them with the LSF and integrating through the trapezoids, gives band fluxes that differ by a median $1.8\times10^{-5}$ (maximum $2.1\times10^{-2}$) over the 439--475 bands with flux; the residual comes from the variation of the LSF width across a band.

\emph{Continuum and sub-pixel position.} On a smooth power law the broadened bands change the band fluxes by at most $1.7\times10^{-4}$. The flux recovered from an unresolved line shifted across a pixel varies by $0.35\%$, against
$24.9\%$ with the trapezoids.

\emph{Spectral S/N threshold.} By default CIGALE-spec discards pixels with S/N$\,<0.1$, negative fluxes included, which can bias faint continua upwards. We refitted T25~48171 with the starting setup ($s=1$, $5000\,{\rm km\,s^{-1}}$, starting $(\log U, Z)$ grid point) and no cut. This adds 25 bands (22 negative) and changes neither the physical parameters (Bayesian $M_\star$ $1.46\pm0.10$ against $1.47\pm0.08\times10^9\,{\rm M}_\odot$, $\mathrm{SFR}_{10}$ consistent with zero in both) nor the Balmer amplitude ($x=1.33\pm0.08$ and $1.34\pm0.08$; $\chi^2_\nu$ from 1.55 to 1.59). The same test on EGS-z11-R0, where the cut removes more bands, is in Sect.~\ref{sec:z11}. For faint continua \texttt{spec\_snr\_min = none} is the safer choice.

\emph{Redshift precision.} In CIGALE the default \texttt{redshift\_decimals}$\,=2$ rounds catalogue redshifts to two decimal places, corresponding to velocity offsets of up to several hundred $\mathrm{km\,s^{-1}}$ at $z\simeq 3\!-\!6$. While broad-band photometry and continuum properties are insensitive to such offsets, misaligned emission-line centroids can prevent the post-fit Balmer iteration from triggering on weak or moderately broad lines. We tested this on two quiescent targets from M25 (whose catalogue redshifts are given to two decimals, and which overlap with the sample of \citealt{Napolitano2026}) by refitting their identical prism spectra with \texttt{redshift\_decimals}$\,=3$ and starting broad widths of both $5000$ and $8000\,{\rm km\,s^{-1}}$.
\begin{itemize}
\item In M25~79522, updating $z$ from $4.90$ to $4.914$ ($\Delta v\simeq 710\,{\rm km\,s^{-1}}$) leaves the stellar parameters completely unchanged ($\log(M_\star/{\rm M}_\odot)=10.85\pm0.02$, age $276$\,Myr, $\mathrm{SFR}_{10}=0$), but allows both starting widths to converge to the same iterated solution ($\chi^2=141.1$ against $149.4$; $s_{\rm broad}=1.70$, ${\rm FWHM}_{\rm BLR}=1750\,{\rm km\,s^{-1}}$, $1\sigma$ range $1000\!-\!2750\,{\rm km\,s^{-1}}$, consistent with the $\sim 2000\,{\rm km\,s^{-1}}$ recovered on the newer reduction of \citealt{Napolitano2026}; $f_{\rm AGN}=0.11\pm0.06$ against $0.31\pm0.18$).
\item In GS-9209 (M25~36729), updating $z$ from $4.66$ to $4.662$ ($\Delta v\simeq 110\,{\rm km\,s^{-1}}$) leaves the reference fit essentially unchanged ($\chi^2=332.4$ against $330.7$, $\log(M_\star/{\rm M}_\odot)=10.69\pm0.02$, $s_{\rm broad}=1.27$, ${\rm FWHM}_{\rm BLR}=5000\,{\rm km\,s^{-1}}$; starting from $8000\,{\rm km\,s^{-1}}$ yields $\chi^2=332.6$ with $s_{\rm broad}=1.53$, confirming that the broad width is weakly constrained by the DJA~v3 prism spectrum alone, $1\sigma$ range $3500\!-\!8000\,{\rm km\,s^{-1}}$, whereas mild continuum slope differences in the DJA~v4 reduction allow the broader wings to emerge more clearly).
\end{itemize}
For spectroscopic line-fitting applications with CIGALE-spec, we therefore recommend setting \texttt{redshift\_decimals}$\,=3$ (or higher for medium- and high-resolution gratings).

\end{appendix}

\end{document}